\documentclass[fleqn,usenatbib]{rasti}

\usepackage{amsmath, amssymb}
\usepackage{graphicx}
\usepackage{booktabs}
\usepackage{placeins}
\usepackage{stfloats}
\usepackage{algorithm}
\usepackage{algpseudocode}
\graphicspath{{figures/}}

\newcommand{\lowert}{t}

\title[Repartitioned TDI]{Robust Bayesian Time-Delay Inference through Posterior Repartitioning}

\author[Drane et al.]{
  Alex Drane\thanks{E-mail: ard78@cam.ac.uk}$^{1,2}$, Namu Kroupa$^{2,3,4}$, Will Handley$^{1,2}$
  \\
  $^{1}$Institute of Astronomy, University of Cambridge, Madingley Road, Cambridge, CB3 0HA, UK \\
  $^{2}$Kavli Institute for Cosmology, Madingley Road, Cambridge, CB3 0HA, UK \\
  $^{3}$Astrophysics Group, Cavendish Laboratory, J.J. Thomson Avenue, Cambridge, CB3 0HE, UK \\
  $^{4}$Yusuf Hamied Department of Chemistry, University of Cambridge, Lensfield Road, Cambridge, CB2 1EW, UK
}

\date{}

\pubyear{2026}

\begin{document}

\maketitle

\begin{abstract}
  Measuring the time delays for multiply-imaged quasars with quantified uncertainty is a crucial part of time-delay cosmography. Bayesian frameworks for this problem offer principled interpretable uncertainty quantification, but suffer from a documented pathological structure that results in nested sampling frequently failing to find the true posterior mode. We find that runs that do converge also under-report the evidence uncertainty to an extent which may affect model comparison and marginalisation. We propose using posterior repartitioning to transfer a distribution fitted to the time delays in one run to other models and to full-resolution data, preserving the posterior and evidence while protecting against mode evaporation.
  On WFI\,J2033$-$4723, repartitioned runs recover the reference time delay reliably, where standard runs often fail, with more faithful evidence uncertainties at lower cost. Without using literature delays, we locate the delay mode with reduced-resolution likelihoods and then repartition the full-resolution likelihood, recovering the delays of HE0435$-$1223 in agreement with an independent narrow-prior run. We demonstrate the pipeline with a novel analysis of RXJ1131$-$1231, yielding model-averaged delays that agree with the literature, a preference for non-stationary mean functions at higher flexknot counts, and a preference for kernels with more memory than a damped random walk.
\end{abstract}


\section{Introduction}
Multiply imaged quasars provide a promising late universe probe for measurement of the Hubble constant $H_0$. Quasars are a particularly bright class of Active Galactic Nuclei (AGN) \citep{Treu_2016,york2000sloan,shen2011catalog,padovani2017active,peterson2001variability}, with stochastic variability in luminosity that provides distinct features when measured over time in photometric studies \citep{Kelly_2009,macleod2010modeling,ulrich1997variability,vaughan2013random}. When a quasar is lensed by a foreground galaxy, geometric and gravitational differences along the paths taken by each image result in measurable time delays between signals. This time delay, in combination with lens mass modelling, kinematics and line-of-sight information, allows us to constrain $H_0$ in the process of time-delay cosmography, a late-universe probe independent of the local distance ladder \citep{refsdal1964,Treu_2016}. The process of time-delay estimation and error quantification is a crucial part of modern attempts to constrain $H_0$ tightly enough to be a useful probe \citep{Wong2020,Birrer_2020,TDCOSMO2025}.

Measurement of the time delay of multiply-imaged quasars -- in our context of a Bayesian framework, time-delay inference (TDI) -- has proven challenging throughout its history. The first discovered lensed quasar, Q0957$+$561 \citep{Walsh1979}, had its delay disputed for over a decade, until further observation broke the disagreement \citep{Vanderriest1989,Press1992,Kundi_1997}. Seasonal gaps in monitoring and variable measurements mean alias time-delay modes may appear to be plausible \citep{mcdougall2025litmusbayesianlagrecovery,Kroupa_structure_2026}. With noisy, multimodal likelihoods, optimisation-based methods and locally exploring samplers often depend on a favourable initialisation to settle in the true delay mode \citep{Liao2015,Kroupa_structure_2026}. 

The Vera C. Rubin Observatory Legacy Survey of Space and Time (LSST) is forecast to increase the number of multiply-imaged quasars in statistically well-defined samples by two orders of magnitude over the next 10~years \citep{LSST2009,Oguri2010,Ivezic2019}. Robustly measuring the time delays of these quasars from an uninformed start point requires automated pipelines and accurate error quantification \citep{Millon2020PyCS3}. PyCS3 has produced successful time-delay measurements using curve-shifting estimators \citep{Tewes_2013_methods}, recently for 18 \citep{Millon_2020_COSMOGRAIL} and 22 \citep{Dux_2025} further lensed quasars. It estimates their uncertainties by generating simulated light curves with known delays and measuring how accurately the estimators recover them \citep{Millon2020PyCS3}. The resulting error bars are an empirical calibration of the estimator, rather than a posterior conditioned on the observed photometry; their reliability depends on how faithfully the simulations capture the features relevant to delay recovery. A joint Bayesian analysis instead makes these modelling assumptions explicit in a likelihood and yields a joint posterior on the time delays, conditional on the adopted forward models and priors, which carries correlated delays into full inference on the lens. It can also be agnostic about the delays. We place an uninformative prior on them and marginalise over models of the quasar's variability, that is, over the choice of kernel function and mean function in a Gaussian process (GP) model \citep{Rasmussen2005,Kroupa_2026}. This makes it well suited to new photometry, where there is no prior knowledge of the delays. This approach traces back, through \citet{Kroupa_2026}, to the Gaussian process method of \citet{hojjati2013robust}, which \citet{Hojjati_Linder_2014} tested on the blinded light curves of the Time Delay Challenge; \citet{Liao2015} summarise the philosophy of that entry as ``complete automation and accuracy of estimation, rather than precision''. We continue to share this philosophy, as do \citet{Kroupa_2026}, and here aim to make such automated inference tractable and robust. 

However, although the log-likelihood makes the time-delay inference problem well posed \citep{Kroupa_structure_2026}, fully Bayesian inference within this framework is limited in practice by the performance of modern samplers. The W-shaped pathology documented in \citet{Kroupa_structure_2026} causes nested sampling (NS) to suffer catastrophic failures to converge to the true posterior maximum for tractable sampler settings, as guaranteed convergence may require intractably large sampler settings, which we aim to show in Section~\ref{sec:uninformed_cost}. This poses a problem to time-delay discovery for unseen data, as a rigorous approach to determine the time delay requires uninformed priors on the time delay; however, for the quadruply lensed HE0435$-$1223, current approaches have required carefully chosen narrow priors to converge \citep{Kroupa_2026}. TD-CARMA \citep{Meyer_2023}, which models light curves with continuous-time autoregressive moving-average (CARMA) Gaussian processes, does place a uniform prior over the full baseline on the delay, using nested sampling, and finds $n_\text{live}=1000$ gives stable results. However, this is only for doubly lensed quasars, which have a single delay, so the central mode occupies a comparatively large prior volume. We target systems with multiple delays, primarily three- and four-image systems, where the prior volume shrinks exponentially with every added delay and the $n_\text{live}$ required for stable results thus grows (Section~\ref{sec:uninformed_cost}). Restricting delays to small absolute values can shift the implied prior on $H_0$ towards larger values \citep{Kroupa_structure_2026}, so we require methods which allow for use of a full-width prior on the time delay while guiding the sampler to the true peak.

In this paper, we briefly outline the inherited framework for time-delay inference using a Gaussian process forward model. We document known issues with mode evaporation of the true posterior peak caused by this likelihood \citep{Kroupa_structure_2026}, a phenomenon frequently known as extinction in materials-science nested sampling \citep{Partay2021materials}. Furthermore we find that converged sampling runs under-report the error bar on the evidence, to a large enough extent to affect model comparison and introduce noise into marginalisation across models. Volume-scaling arguments project the cost of running with settings large enough to ensure sampler convergence. Posterior repartitioning is presented as a solution: the product of the prior and likelihood, the unnormalised posterior, is repartitioned into a new prior and likelihood with the same product, with the new prior placed where the posterior lies, which guides the sampler towards the true peak. We use novel schemes that repartition time-delay parameters between different quasar models from converged runs, and that run downsampled low-resolution likelihoods to reliably determine the time delays with more faithful evidence uncertainties.

We approximate the posterior in this paper with mixtures of multivariate Student-$t$ distributions. A mixture is tractable to sample and has a closed-form marginal distribution (Appendix~\ref{app:student_t}), which allows us to marginalise over nuisance parameters. It can also be widened by inflating the scale matrix of each component. When used as a repartitioned prior, this keeps enough prior support over the posterior that, in principle, the sampler can converge to it.

In this paper we use data from the quasar WFI\,J2033$-$4723 \citep{morgan2004wfi,vuissoz2008cosmograil} as an irregularly sampled multi-delay likelihood target. It is intermediately difficult for samplers to explore, while remaining cheap enough to repeat runs and document sampler behaviour, and directly comparable results are provided in \citet{Kroupa_2026}. We also perform limited analysis of the quasar HE0435$-$1223 \citep{wisotzki2002he,Bonvin_2017} as a more difficult problem, specifically for its fourth image and larger, more densely sampled light curves, which add an extra time-delay dimension and substantially more expensive likelihood evaluation, and present a novel analysis of RXJ1131$-$1231 \citep{Tewes_2013}.

Section~\ref{sec:background} sets out the Gaussian process model and nested-sampling framework. Section~\ref{sec:sampling_problems} examines the sampling and evidence-estimation problems; Section~\ref{sec:methodology} develops repartitioning and Section~\ref{sec:cross_kernel} tests it on WFI\,J2033$-$4723. Sections~\ref{sec:model} and~\ref{sec:rx_pipeline} apply the approach to HE0435$-$1223 and RXJ1131$-$1231, followed by discussion and conclusions.

\section{Background}
\label{sec:background}
This section sets out the framework we inherit from \citet{Kroupa_2026} for performing Bayesian inference on quasar photometry data. The framework is built to reduce systematic assumptions in the analysis. These are model choices, such as the kernel, which encodes underlying AGN behaviour, and the mean function, which sets stationarity, as well as prior choices which restrict the values of the time delays. We introduce nested sampling as the algorithm used for performing this inference, and outline why it is an appealing approach in theory. However, we also identify bottlenecks in the approach, and common failure modes of the technique caused by the global structure of the likelihood.

\subsection{Bayesian forward model}
\label{sec:bayesian_modelling}

Following the Gaussian process approach to time-delay inference of \citet{hojjati2013robust}, we adopt the forward model of \citet{Kroupa_2026}, which treats the observed magnitudes of a multiply-imaged quasar as a single multi-output GP,
\begin{equation}
  \label{eq:multioutput_gp}
  \mathbf{y} \sim \mathcal{N}\!\left(\mathbf{m}(\theta),\, K(\theta)\right),
\end{equation}
where $\mathbf{y}$ stacks the per-image magnitude vectors $\mathbf{y}_\text{A}, \mathbf{y}_\text{B}, \dots$, each recorded at the $n_\text{ep}$ epochs $\mathbf{t} = [t_1,\dots,t_{n_\text{ep}}]^\top$.

A reference image A carries the intrinsic variability, and every other image is a shifted copy of it,
\begin{align}
  \label{eq:mean_functions}
  \mathbf{m}_\text{A} &= \bar{y}_\text{A}\,\mathbf{1} + \mathbf{m}_\text{fk}(\mathbf{t}), \notag \\
  \mathbf{m}_i &= \mathbf{m}_\text{A}\!\left(\mathbf{t} + \Delta t_{\text{A}i}\mathbf{1}\right) + \Delta m_{\text{A}i}\,\mathbf{1},
  \qquad i \neq \text{A},
\end{align}
where $\bar{y}_\text{A}$ is the mean of $\mathbf{y}_\text{A}$, $\mathbf{1} = [1,\dots,1]^\top$, and $\Delta t_{\text{A}i}$ and $\Delta m_{\text{A}i}$ are the time delay and magnitude offset of image $i$ relative to A; a positive $\Delta t_{\text{A}i}$ means image $i$ leads A, since a feature of A at time $t_0$ appears in image $i$ at $t_0-\Delta t_{\text{A}i}$. Stacking the $\mathbf{m}_i$ gives $\mathbf{m}(\theta)$.

The mean function $\mathbf{m}_\text{fk}$ is a flexknot \citep{ormondroyd2025nonparametric}: a piecewise-linear function through $n_\text{fk}$ knots $\{(t^{(\text{fk})}_n, y^{(\text{fk})}_n)\}$, continued linearly beyond the outermost pair,
\begin{equation}
  \label{eq:flexknot}
  m_\text{fk}(t) =
  \begin{cases}
    0, & n_\text{fk} = 0, \\
    c_\text{fk}, & n_\text{fk} = 1, \\
    \mathrm{spline}\!\left(t;\{(t^{(\text{fk})}_n, y^{(\text{fk})}_n)\}\right), & n_\text{fk} \geq 2,
  \end{cases}
\end{equation}
with the outer knots pinned to $t_1$ and $t_{n_\text{ep}}$, leaving $2n_\text{fk} - 2$ free parameters for $n_\text{fk} \geq 2$ (the $n_\text{fk}$ $y$-values and the $n_\text{fk}-2$ interior knot positions), one for $n_\text{fk} = 1$ and none for $n_\text{fk} = 0$. The interior knot positions take a sorted-uniform prior over $t_1 \leq t^{(\text{fk})}_2 \leq \dots \leq t^{(\text{fk})}_{n_\text{fk}-1} \leq t_{n_\text{ep}}$, and $n_\text{fk}$ is itself a discrete model choice, which together with the eleven kernels of Appendix~\ref{app:kernels} gives the model variants marginalised over by \citet{Kroupa_2026}.

The covariance is assembled blockwise from a stationary kernel $k$, evaluated on the delay-shifted epochs,
\begin{equation}
  \label{eq:cov_blocks}
  K_{ij} = K\!\left(\mathbf{t} + \Delta t_{\text{A}i}\mathbf{1},\; \mathbf{t} + \Delta t_{\text{A}j}\mathbf{1}\right),
  \qquad \Delta t_{\text{AA}} \equiv 0,
\end{equation}
where $K(\mathbf{u},\mathbf{v})_{ab} = k(u_a, v_b)$. Each image additionally carries its reported measurement errors $\sigma_i$ alongside one adjustable white-noise parameter $\sigma$ shared across images, and a differentiable microlensing term $K_\mu$ (extra variability in each image caused by stars in the lens galaxy) from a squared-exponential (SE) kernel of amplitude $A_\mu$ and length scale $\ell_\mu$,
\begin{equation}
  \label{eq:noise_block}
  \Sigma_i = \mathrm{diag}(\sigma_i)^2 + \sigma^2 \mathbf{I},
  \qquad
  k_\mu(\tau) = A_\mu^2 \exp\!\left(-\frac{\tau^2}{2\ell_\mu^2}\right),
\end{equation}
with $\tau = |t - t'|$. The microlensing hyperparameters $(A_\mu, \ell_\mu)$ are shared across images, but each image carries an independent realisation, so $K_\mu$ enters the diagonal blocks only and contributes no cross-image covariance,
\begin{equation}
  \label{eq:full_covariance}
  K(\theta)_{ij} =
  \begin{cases}
    K_{ii} + K_\mu + \Sigma_i, & i = j, \\
    K_{ij}, & i \neq j,
  \end{cases}
\end{equation}
which together with $\mathbf{m}(\theta)$ determines the likelihood of Eq.~\eqref{eq:gp_likelihood}. The kernel $k$ is drawn from the families of Appendix~\ref{app:kernels}, and the full parameter vector is $\theta = (\mathbf{m}_\text{fk},\, \{\Delta t_{\text{A}i}, \Delta m_{\text{A}i}\},\, \sigma,\, A_\mu,\, \ell_\mu,\, \text{kernel hyperparameters})$.

For uninformed runs, the original delay prior is $\pi(\boldsymbol{\Delta t}) = \prod_{i\neq\mathrm{A}} \mathcal{U}(\Delta t_{\mathrm{A}i};-\Delta t_\mathrm{range},\Delta t_\mathrm{range})$, where $\Delta t_\mathrm{range}=t_{n_\text{ep}}-t_1$ is the observing baseline, so the bounds require no literature delay information. The full prior ranges from \citet[Table~I]{Kroupa_2026} are reproduced in Table~\ref{tab:forward_model_priors} (Appendix~\ref{app:priors}), which distinguishes the broad delay prior used here from their literature-centred HE0435$-$1223 prior.

\subsection{Marginalising across models}
To reduce the systematic introduced by the choice of forward model, which places an implicit prior on the quasar's intrinsic variability, we marginalise over the discrete grid of kernel and mean-function models and determine the time delays agnostically \citep{Simpson2021marginalised,Kroupa2024marginalised}. Under Bayesian model averaging \citep{Hoeting_1999} the delay posterior is the evidence-weighted mixture of the per-model posteriors,
\begin{equation}
  \label{eq:bma}
  p(\Delta t \mid \mathbf{y}) = \sum_{k=1}^{K} w_k\, p(\Delta t \mid \mathbf{y}, M_k),
  \qquad
  w_k = \frac{Z_k}{\sum_{j=1}^{K} Z_j},
\end{equation}
where $Z_k$ is the evidence of model $M_k$ and the weights $w_k$ assume a uniform prior over the forward models (Section~\ref{sec:bayesian_modelling}).

We may also compare kernels or stationarity assumptions by marginalising over the other model axis, e.g.\ with equal prior weight on each mean-function choice the evidence of kernel $k$ is $Z_k = \frac{1}{M}\sum_{m=1}^{M} Z_{km}$, where $M$ is the number of mean-function choices. This allows us to make statements about the underlying AGN variability.

\subsection{Nested sampling}
\label{sec:ns}

Nested sampling \citep{Skilling2006,ashton,buchner2023nested} evaluates the Bayesian evidence
\begin{equation}
  \label{eq:evidence}
  Z = \int \mathcal{L}(\theta)\,\pi(\theta)\,\mathrm{d}\theta
\end{equation}
by transforming the $d$-dimensional integral into a one-dimensional integral over the prior volume $X$ enclosed within an iso-likelihood contour,
\begin{equation}
  \label{eq:prior_volume}
  X(\lambda) = \int_{\mathcal{L}(\theta) > \lambda} \pi(\theta)\,\mathrm{d}\theta,
\end{equation}
so that $Z = \int_0^1 \mathcal{L}(X)\,\mathrm{d}X$. A population of $n_\text{live}$ live points, initially drawn from the prior, is iteratively shrunk by discarding the lowest-likelihood point and replacing it with a new point drawn from the prior subject to $\mathcal{L}(\theta) > \mathcal{L}_\text{worst}$. Each iteration $i$ shrinks the enclosed prior volume in expectation by a factor $t_i = X_i/X_{i-1} \sim \mathrm{Beta}(n_\text{live}, 1)$ \citep{Skilling2004}, giving $\mathbb{E}[\log X_i] = -i/n_\text{live}$ for a single deletion; deleting $n_\text{delete}$ points per iteration, as we do, gives $\mathbb{E}[\log t_i] \approx -n_\text{delete}/n_\text{live}$ \citep{yallup2026nestedslicesamplingvectorized}. The evidence and its uncertainty follow from the resulting sequence of $(\mathcal{L}_i, X_i)$ pairs \citep{Skilling2006}, which also yield the nested-sampling posterior weights $\omega_i$ (with $\sum_i \omega_i = 1$) used throughout this work to form posterior-weighted expectations $\langle f\rangle_{\mathcal{P}} = \sum_i \omega_i\,f(\theta_i)$.

The total runtime of a nested sampling run scales as \citep{Handley2015,petrosyan2022supernestacceleratednestedsampling}
\begin{equation}
  \label{eq:runtime}
  T \propto T_\mathcal{L} \times f_\text{sampler} \times D_\mathrm{KL} \times n_\text{live},
\end{equation}
where $T_\mathcal{L}$ is the cost of a single likelihood evaluation, $f_\text{sampler}$ is an efficiency factor that depends on the sampler, and $D_\mathrm{KL}$ is the Kullback-Leibler divergence between the posterior and the prior \citep{Trotta_2008}, related to the evidence and the posterior-averaged log-likelihood by
\begin{equation}
  \label{eq:evidence_decomposition}
  \log Z = \langle\log\mathcal{L}\rangle_{\mathcal{P}} - D_\mathrm{KL},
\end{equation}
where $\langle\log\mathcal{L}\rangle_{\mathcal{P}} = \sum_i \omega_i \log\mathcal{L}(\theta_i)$ is the posterior-weighted expectation of the log-likelihood.

Throughout this work we use the \textsc{BlackJAX} implementation of nested slice sampling \citep{Neal2003slice,cabezas2024blackjax,yallup2026nestedslicesamplingvectorized}, which evolves a batch of live points simultaneously in order to utilise the parallel processing capabilities of modern graphics processing units (GPUs). All runs were performed on NVIDIA A100 GPUs \citep{nvidia2020a100}; the speed of \textsc{BlackJAX}'s GPU-native nested sampling on this hardware is what made the relatively large number of repeated runs in this work feasible.

\section{Problems faced by sampling time-delay inference}
\label{sec:sampling_problems}

Despite the time-delay inference problem being well posed \citep{Kroupa_structure_2026}, sampling it in practice is difficult. This section sets out why, and what it would cost to overcome by brute force. Section~\ref{sec:wshape} describes the W-shaped pathology of the likelihood, which causes nested sampling to lose the mode at the true delay. Section~\ref{sec:toy_collisions} shows how coincidences between epochs add a comb of notches and split peaks to it. Section~\ref{sec:Cholesky} describes the $\mathcal{O}(N^3)$ cost of each likelihood evaluation. Section~\ref{sec:more_datapoints} combines the two to estimate how the cost of a converged run scales with the number of epochs. Section~\ref{sec:cannot_outsample} shows on WFI\,J2033$-$4723 that even converged runs under-report the uncertainty on the evidence, and that neither more live points nor more inner Markov chain Monte Carlo (MCMC) steps fix this. Together these motivate the repartitioning methods of Section~\ref{sec:methodology}.

\subsection{The W-shaped pathology}
\label{sec:wshape}
With a finite number of live points, a mode can be lost in two ways. It may never be discovered if its prior volume is smaller than about $1/n_\text{live}$ \citep{Skilling2023idea,Partay2010configurational,Martiniani2014superposition}. Alternatively, it may be discovered and then lose all of its live points by chance, after which nested sampling cannot recover it \citep{Partay2021materials,Buchner2026}. We call this mode evaporation. The posterior and evidence are then wrong, and a single run may not show it, so it is hard to identify without inspecting the run, having prior knowledge of the posterior, or performing repeated runs. The standard remedy is more live points \citep{Higson2019dynamic,Buchner2026}, but this is costly and does not necessarily guarantee convergence in every case. For our application the cause is the first route: the documented W-shaped pathology means the main time-delay mode is never discovered, due to its very small prior volume, rather than being discovered and then stochastically lost \citep{Kroupa_structure_2026}. We aim to illustrate this in Section~\ref{sec:uninformed_cost}.

\begin{figure}
  \centering
  \includegraphics[width=\columnwidth]{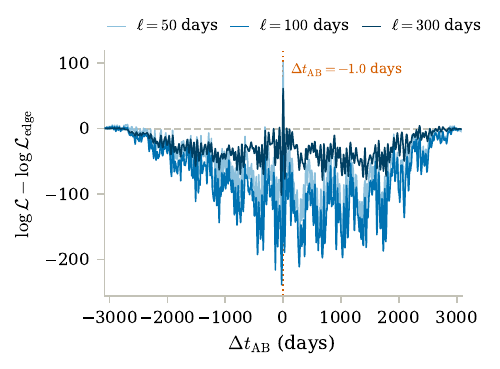}
  \caption{One-dimensional log-likelihood slices along $\Delta t_{\text{AB}}$ for RXJ1131$-$1231 with the Mat\'ern-3/2 (M32) kernel at length scales $\ell=50$, $100$ and $300$ days (light to dark blue). A narrow central peak lies between raised large-delay flanks, with intermediate alias peaks (Section~\ref{sec:wshape}). The dotted orange line marks $\Delta t_{\text{AB}}=-1.0$ days.}
  \label{fig:wshape_rxj}
\end{figure}

The shape is most easily seen in a one-dimensional slice of the likelihood along a single delay, shown in Fig.~\ref{fig:wshape_rxj} for RXJ1131$-$1231. As the delay grows the shifted light curves overlap less and less. The overlapping parts remain correlated through the cross-image blocks of Eq.~\eqref{eq:cov_blocks}. Parts lying more than a kernel length scale from the other shifted light curve contribute almost nothing to them. A growing fraction of each light curve is therefore modelled independently, sharing only hyperparameters with the other images. With no cross-image correlation enforced on that fraction, the GP is fit almost freely and so attains a high likelihood. As the fraction grows with the delay, the flanks of $\log\mathcal{L}$ rise approximately linearly towards either edge of the prior \citep{Kroupa_structure_2026}. Between the flanks the model is forced to correlate genuinely overlapping but misaligned data, and the likelihood falls steeply; the seasonal gaps in monitoring imprint the comb of alias peaks visible there. Only at the reference delay is the likelihood no longer penalised by poor cross-correlation, producing a narrow spike, with the two flanks and the central peak together giving the characteristic W.

\subsection{Coincident epochs and likelihood structure}
\label{sec:toy_collisions}

\begin{figure}
  \centering
  \includegraphics[width=\columnwidth]{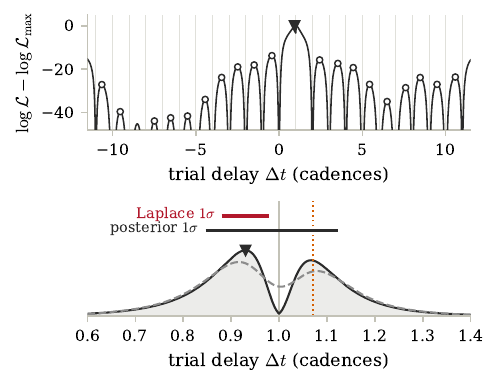}
  \caption{Epoch coincidences in a toy model: two light curves sampled at the same $12$ unit-cadence epochs, exponential kernel $k(\tau)=k(0)\,e^{-|\tau|/\ell}$ with $k(0)=1$ and correlation length $\ell=2$ cadences, noise $\sigma=0.15$, no microlensing term, true delay $1.07$. \emph{Top:} log-likelihood against trial delay for one realisation. Grey lines mark the coincidence delays (the integers), the triangle the global maximum, which is also the MAP, and the open circles the other local maxima, at which a local optimiser can stop. \emph{Bottom:} the same realisation near the coincidence at $\Delta t=1$, with a flat prior on $0.6\le\Delta t\le1.4$. The solid curve is the posterior, the dashed curve a kernel density estimate from $1000$ evenly spaced posterior quantiles, the grey vertical line the coincidence, and the dotted orange line the true delay. The bars above the peaks show the posterior $1\sigma$ interval, between the 15.9th and 84.1st percentiles, and the Laplace $1\sigma$ interval, given by the MAP $\pm$ the curvature-derived standard deviation. Here the MAP lies on the wrong side of the coincidence and its Laplace interval misses the true delay.}
  \label{fig:toy_collisions}
\end{figure}

Consider two light curves with no microlensing term ($K_\mu=0$) and equal, independent measurement errors on the two points of each coinciding pair. An \emph{epoch coincidence} occurs at a trial delay when an epoch of one light curve coincides with an epoch of the other. At a coincidence the log-likelihood factorises exactly into the log-likelihood $\log\mathcal{L}_\text{merged}$ of the data with each coinciding pair replaced by its mean, and a penalty on the difference $d_p$ within each pair $p$ (Appendix~\ref{app:coincidences}):
\begin{equation}
  \log\mathcal{L}=\log\mathcal{L}_\text{merged}-\sum_{p}\left[\frac{d_p^2}{4\sigma^2}+\tfrac12\log(4\pi\sigma^2)\right].
\end{equation}
When the pairs disagree by more than the noise, moving the delay slightly off the coincidence lets the light curve itself account for the disagreement, so a coincidence can create a narrow notch in the log-likelihood, although changes in the rest of the likelihood can also suppress it. In a toy model with the exponential (damped-random-walk) kernel, $k(\tau)=k(0)\,e^{-|\tau|/\ell}$ (Fig.~\ref{fig:toy_collisions}, top), the notches cut the log-likelihood into a comb with a local maximum in each arch, and a local optimiser can stop at one of these instead of the global maximum.

When the true delay lies close to a coincidence, the notch can split its peak in two, one maximum near the true delay and one near its mirror image across the coincidence, and the noise realisation decides which is higher (Fig.~\ref{fig:toy_collisions}, bottom). The maximum a posteriori (MAP) delay can therefore land on the wrong side of the coincidence, where its curvature error bar is narrow and misses the true delay. Near a coincidence the MAP and its local error bar are an unreliable summary and the full posterior is needed. It should be examined directly, since a kernel density estimate of posterior samples smooths over the narrow notch between the two peaks, so the gap can be hidden in plotted marginals.

How strong this structure is depends on the kernel and its length scale. The notches are deep only when the kernel decorrelates appreciably between neighbouring epochs compared with the noise, $[k(0)-k(h)]/\sigma^2\gg1$ for cadence $h$ (Appendix~\ref{app:coincidences}); for a correlation length much longer than the cadence, and for smooth kernels, which decorrelate far less between neighbouring epochs, the comb is still there but its notches are shallow and less sharp. Related fine structure is visible in likelihood slices of real light curves (Fig.~\ref{fig:wshape_rxj}; fig.~6 of \citealt{Kroupa_structure_2026}), mixed with the alias peaks from seasonal gaps, and the split peak also appears in the toy model of \citet{Kroupa_structure_2026} (Appendix~\ref{app:coincidences}). In the exponential-kernel, zero-flexknot posterior of WFI\,J2033$-$4723 a marginal-density dip at one coincidence delay reproduces in independent runs, but we have not been able to show that the peak is split. A smooth fitted prior need not reproduce every notch, because the likelihood correction preserves the target.

\subsection{Cholesky \texorpdfstring{$\mathcal{O}(N^3)$}{O(N³)} cost of likelihood evaluation}
\label{sec:Cholesky}
The likelihood of the forward model outlined is given by the following \citep{Rasmussen2005}:
\begin{align}
  \label{eq:gp_likelihood}
  \log\mathcal{L}(\theta) = &-\frac{1}{2}\left(\mathbf{y} - \mathbf{m}(\theta)\right)^\top K(\theta)^{-1} \left(\mathbf{y} - \mathbf{m}(\theta)\right) \notag \\
  &- \frac{1}{2}\log\left|K(\theta)\right| - \frac{N}{2}\log(2\pi),
\end{align}
where $\mathbf{y}$ is the vector of $N = n_\text{lc}\,n_\text{ep}$ observed magnitude measurements stacked across all $n_\text{lc}$ light curves and $n_\text{ep}$ epochs, $\mathbf{m}(\theta)$ is the GP mean function evaluated at the trial time delays, magnitude offsets and flexknot parameters, and $K(\theta)$ is the $N \times N$ covariance matrix built from the GP kernel hyperparameters in $\theta$.

Evaluating the likelihood requires a Cholesky decomposition. Computing this bottlenecks the likelihood evaluation time $T_\mathcal{L}$, restricting the speed of the sampling process. As $T_\mathcal{L}$ scales as $\mathcal{O}(N^3)$, observing more epochs or more light curves increases the computational cost accordingly. In particular, WFI\,J2033$-$4723 carries $n_\text{ep} = 218$ epochs across $n_\text{lc} = 3$ light curves, and HE0435$-$1223 carries $884$ across $n_\text{lc} = 4$ \citep{Kroupa_2026}. Thus $N_\text{HE}/N_\text{WFI} = 3536/654 = 5.41$, and a single likelihood evaluation is $\approx 158$ times more expensive. This bottlenecks the nested sampling run, as $T \propto T_\mathcal{L}$ by Eq.~\eqref{eq:runtime}.

\subsection{Quantifying the tractability of time-delay inference}
\label{sec:more_datapoints}
\label{sec:uninformed_cost}
Here, we quantify the cost of performing an inference on this likelihood target, using scaling arguments about the prior volume of the central mode in the W-shaped pathology \citep{Kroupa_structure_2026}. Adding more data worsens the pathology making sampler failure to converge more frequent, as the odds of discovering the central mode decrease. We assume that the number of live points needed to discover the central mode scales inversely with the prior volume of the central mode. This matches the materials-science result that a basin occupying much less than $1/n_\text{live}$ of the volume is unlikely to be sampled \citep{Partay2010configurational,Partay2014hardspheres}, which is also noted in the nested-sampling review of \citet{buchner2023nested} and, as the non-discovery risk $(1-p)^K$, by \citet{Buchner2026}. More generally, Skilling observes that finding a posterior domain occupying a fraction $v$ of the prior may require of order $1/v$ exploratory samples, which he writes as $e^{H}$ with $H=D_\mathrm{KL}$ \citep{Skilling2023idea}. In the rest of this subsection, we use these arguments to derive approximate runtime scaling laws for reliable inference. This quantification is not an absolute measure of the cost, but a relative scaling between two inference problems. The first is the quasar WFI\,J2033$-$4723, which has been tractably sampled to find the time delay. The second is HE0435$-$1223, which has so far required restricted priors to converge because of the extremity of the W-shape here, and which fails despite a $100\times$ increase in live points \citep{Kroupa_2026}. We suggest that a far larger increase would be required to guarantee convergence, which would be intractable to run.

For an uninformed analysis we take the delay-prior width to be $2\Delta t_\mathrm{range}$ as in \citet{Kroupa_2026}. The W-shaped pathology causes samplers to frequently fail: it was observed for HE0435$-$1223 that up to a $100\times$ increase in live points still failed to converge to the time delay \citep{Kroupa_2026}. To project the cost of buying convergence, we consider the effect of scaling the number of observations on the number of live points required. We have a prior width proportional to the observing baseline, i.e.\ $\Delta t_\mathrm{range}\propto n_\text{ep}$ typically. The prior-volume fraction of the region from which the sampler can discover the central mode then falls as $v\propto n_\text{ep}^{-M(1+\alpha)}$, where $M$ is the number of independent delays and $0\leq\alpha\leq\tfrac12$, between $n_\text{ep}^{-M}$ if its widths stay fixed and $n_\text{ep}^{-3M/2}$ if they contract with the posterior (Appendix~\ref{app:cost_scaling}). 
Under the assumptions listed in Appendix~\ref{app:cost_scaling}, holding the other factors in Eq.~\eqref{eq:runtime} comparable then gives
\begin{align}
  \label{eq:nlive_bound}
  n_\text{live} &\propto n_\text{ep}^{\,M(1+\alpha)}, \\
  \label{eq:compute_cost}
  T &\propto n_\text{ep}^{\,3+M(1+\alpha)},
  \qquad 0\leq\alpha\leq\tfrac12.
\end{align}
For three delays this ranges from $n_\text{ep}^{6}$ to $n_\text{ep}^{7.5}$: quadrupling the epoch count gives a cost increase of roughly three to four orders of magnitude. Calibrating the normalisation against the observed failure rate (Appendix~\ref{app:cost_scaling}) gives a three-order-of-magnitude increase in the number of live points required for HE0435$-$1223. Combining this with the roughly two-order-of-magnitude likelihood cost ratio gives a runtime increase of roughly five orders of magnitude. The observed WFI runtimes of $0.2$ to $6$ A100 GPU-hours then yield an illustrative extrapolated HE cost of roughly $10^4$ to $10^6$ GPU-hours, which still lies far outside the bounds of tractability. The unknown discovery width therefore controls the normalisation; however, even modest estimates still demand technique improvements to allow sampling over a fully uninformed prior.

\subsection{Unfaithful reported error bars in evidence}
\label{sec:cannot_outsample}

We repeat runs with different random seeds for the same quasar model on WFI, using \textsc{BlackJAX}. This lets us measure the failure rate of nested sampling to converge to the true posterior mode. It also lets us inspect the empirical distribution of evidences across runs, and so measure the true variance $\sigma^2$ of the evidence estimator for a single run. This contrasts with the simulated error bar that \textsc{anesthetic} \citep{Handley2019,Higson2018sampling} provides. The distinction between this internally reported (geometric) uncertainty and the additional uncertainty from imperfect sampling (mixing uncertainty) is made explicit by \citet{yallup2026nestedslicesamplingvectorized}, and \citet{higson2018nestcheck} estimate such implementation-specific effects from the excess of the run-to-run variation over the single-run error estimate. In ideal nested sampling the single-run error estimate approximately equals the run-to-run standard deviation \citep{Fowlie2023}, so a ratio above one indicates a departure from ideal sampling. We observe a trend of largely under-reported error bars, as the true variance exceeds that reported by \textsc{anesthetic}, which we track through the ratio $\sigma_\text{emp}/\sigma_\text{int}$ of the empirical standard deviation to the reported error. For each $(n_\text{live}, r)$ setting, $\sigma_\text{emp}$ is the standard deviation of $\log Z$ across the converged seeds and $\sigma_\text{int}$ the root mean square of their \textsc{anesthetic} errors, so both are conditional on convergence. Too few inner MCMC slice steps would leave the samples within a run insufficiently decorrelated, and the reported error bar smaller than that of a well-mixed run. To exclude this possibility, we measure the ratio across a range of inner MCMC step settings. We classify a run as converged if all of its final $n_\text{live}$ live points lie within $10\sigma$ of the reference delay of \citet{Kroupa_2026} in each delay ($\Delta t_\mathrm{AB}=34.7\pm1.9$, $\Delta t_\mathrm{AC}=-24.0\pm2.5$ days, from the same Gaussian-process framework, marginalised over its kernel and mean-function choices), and as a failure otherwise. At termination, these final live points occupy the highest-likelihood region. This agrees with the posterior mass near the reference in every run: converged runs place at least $70\%$ of their posterior mass within this box, failed runs at most $16\%$.

\begin{figure}
  \centering
  \includegraphics[width=\columnwidth]{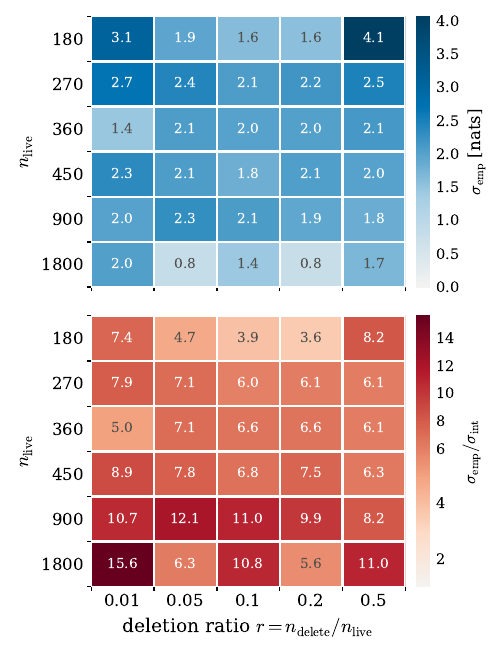}
  \caption{Empirical evidence scatter $\sigma_\text{emp}$ (top) and the under-reporting ratio $\sigma_\text{emp}/\sigma_\text{int}$ (bottom) across the settings tested, over $n_\text{live}$ (rows) and deletion ratio $r=n_\text{delete}/n_\text{live}$ (columns). Each $(n_\text{live}, r)$ setting uses only the seeds that converged to the reference delay. $\sigma_\text{emp}$ decreases more slowly with $n_\text{live}$ than $\sigma_\text{int}$, so the ratio remains well above unity across the tested range: faithful evidence errors are not reached within the tractable range tested.}
  \label{fig:sigma_ratio_vs_nlive}
\end{figure}

\begin{figure}
  \centering
  \includegraphics[width=\columnwidth]{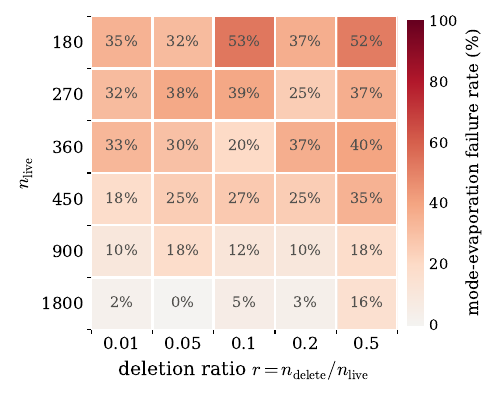}
  \caption{Mode-evaporation failure rate across the settings tested, as a function of $n_\text{live}$ (rows) and deletion ratio $r=n_\text{delete}/n_\text{live}$ (columns). A run fails unless all of its final live points lie within $10\sigma$ of the reference delay in each delay (Section~\ref{sec:cannot_outsample}). Failures fall steeply with $n_\text{live}$, but even at $n_\text{live}=1800$ the central mode still evaporates in up to $16\%$ of runs.}
  \label{fig:failure_rate_vs_nlive}
\end{figure}

\begin{figure}
  \centering
  \includegraphics[width=\columnwidth]{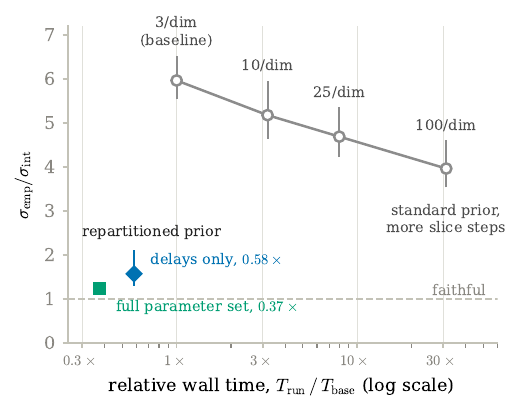}
  \caption{Empirical-to-internal error-bar ratio $\sigma_\text{emp}/\sigma_\text{int}$ against relative wall-time cost, on the real WFI data (exponential kernel, zero flexknots). Standard runs at $3$, $10$, $25$ and $100$ inner MCMC steps per dimension are compared with posterior repartitioning at $3$ steps per dimension, with a repartitioned prior on the delays only and on the full parameter set. Costs are mean wall times of converged runs, relative to the standard $3$-step runs, $T_\mathrm{run}/T_\mathrm{base}$. More steps cost proportionally more but reduce the ratio only modestly, whereas repartitioning brings it substantially closer to unity at $\sim60\%$ (delays only) or $\sim40\%$ (full parameter set) of the standard $3$-step cost.}
  \label{fig:cost_vs_faithfulness}
\end{figure}

Across the $(n_\text{live}, r)$ settings tested the empirical evidence scatter decreases more slowly with $n_\text{live}$ than the \textsc{anesthetic} error, so the under-reporting ratio $\sigma_\text{emp}/\sigma_\text{int}$ remains well above unity throughout the tested range (Fig.~\ref{fig:sigma_ratio_vs_nlive}). The accompanying mode-evaporation failure rate falls steeply with $n_\text{live}$ and shows no clear trend with the deletion ratio $r$, but even at $n_\text{live}=1800$, failures remain at some settings (Fig.~\ref{fig:failure_rate_vs_nlive}). Fig.~\ref{fig:cost_vs_faithfulness} shows that the linear increase in cost from more inner MCMC steps buys very little faithfulness, and increasing the live point count does not fix this either. By contrast, posterior repartitioning brings the ratio down to $\sigma_\text{emp}/\sigma_\text{int} = 1.57^{+0.55}_{-0.27}$ with a repartitioned prior on the delays only ($10$ seeds) and $1.24^{+0.13}_{-0.10}$ on the full parameter set ($60$ seeds), at $0.58\times$ and $0.37\times$ the wall-time cost of converged standard runs, excluding the one-off cost of fitting the repartitioned prior.

\begin{figure}
  \centering
  \includegraphics[width=\columnwidth]{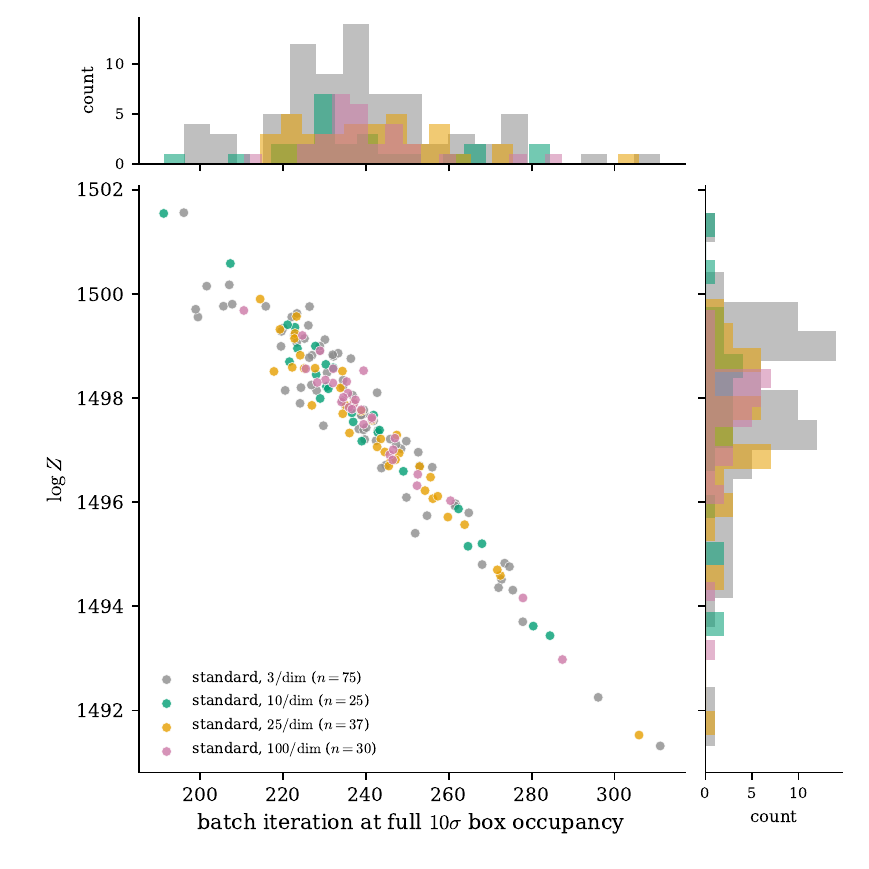}
  \caption{Mode exploration timing versus evidence for standard runs at the four inner slice-step settings of Fig.~\ref{fig:cost_vs_faithfulness}. For each run, the horizontal coordinate is the recorded dead-point index at which all live points first occupy the $10\sigma$ delay box, divided by $n_\text{delete}=27$ to express it in \textsc{BlackJAX} batch iterations \citep{yallup2026nestedslicesamplingvectorized}, matching $i_\ast$ in Eq.~\eqref{eq:lockin_variance}. Later occupation is associated with lower $\log Z$ across all four settings.}
  \label{fig:lockin_vs_logZ}
\end{figure}

This is consistent with the extreme difficulty of the sampler in discovering the central peak, which leads to run-to-run variation in the number of iterations $i_\ast$ before all live points populate the true mode. Each iteration removes $n_\text{delete}$ live points and contracts the enclosed prior volume by $\Delta\log X \approx -n_\text{delete}/n_\text{live}$ \citep{yallup2026nestedslicesamplingvectorized}, so the log-volume enclosed at lock-in, $\log X_{i_\ast}$, decreases linearly with $i_\ast$. A run that populates the central peak later therefore attributes less prior volume to it. Since the central peak dominates $Z = \int_0^1 \mathcal{L}(X)\,\mathrm{d}X$, the evidence follows this volume and, heuristically,
\begin{align}
  \log X_{i_\ast} &\approx -\frac{n_\text{delete}}{n_\text{live}}\, i_\ast, \nonumber\\
  \mathrm{Var}[\log Z] &\approx \left(\frac{n_\text{delete}}{n_\text{live}}\right)^{2} \mathrm{Var}[i_\ast].
  \label{eq:lockin_variance}
\end{align}
To illustrate this, we track the number of iterations before every live point is within $10\sigma$ of the reference delay of \citet{Kroupa_2026}, as a proxy for every live point occupying the true mode. We observe a strong negative correlation with the final $\log Z$ obtained (Fig.~\ref{fig:lockin_vs_logZ}). This correlation suggests that mode discovery contributes to evidence scatter beyond the expected Skilling error \citep{Skilling2006}. This contribution varies between runs but is absent from the internal error of any single run, so the scatter between runs exceeds the reported uncertainty, which is why independent repeats are needed. Estimating uncertainty from independent runs also appears in materials-science nested sampling \citep{Partay2021materials}.

Over the settings tested, the empirical evidence scatter decreases less rapidly than the reported uncertainty. The observed correlation with mode lock-in time suggests an additional contribution associated with mode discovery, but these experiments do not determine its asymptotic scaling. Raising the inner slice steps from $3$ to $100$ per dimension, a $31\times$ increase in cost, leaves the ratio at $4.0\pm0.5$, so neither increasing the number of live points nor increasing the number of slice steps recovers faithful evidence uncertainties within the tested settings. If this trend were to continue, a ratio of one could require approximately $10^4$ steps per dimension, although the cost becomes intractable long before this.

\section{General methods}
\label{sec:methodology}
The previous section clearly shows two major difficulties in sampling with the full prior on the delays, namely that runs can lose the central mode, and their internal evidence errors understate the variation between runs. Here we investigate whether posterior repartitioning addresses both difficulties while preserving the original posterior and evidence. This section introduces the general tools: posterior repartitioning, Student-$t$ mixture fitting, and cross-model inference. Section~\ref{sec:cross_kernel} specialises them to repartitioning across GP kernels and tests them on WFI\,J2033$-$4723, and Section~\ref{sec:model} specialises them to downsampled runs. Previous repartitioning methods fit normalising flows \citep{prathaban2025acceleratednestedsamplingposterior} or use a stochastic superposition of discrete candidate priors \citep{petrosyan2022supernestacceleratednestedsampling}. A Student-$t$ mixture instead has parameters that correspond directly to the location, scale and tail weight of each mode. It is therefore straightforward to interpret and to fit by direct optimisation, rather than by training a neural network as the flow-based methods do.

\subsection{Posterior repartitioning}
\label{sec:repartitioning}

The posterior depends on the prior $\pi(\theta)$ and likelihood $\mathcal{L}(\theta)$ only through their product, so any pair $(\tilde{\mathcal{L}}, \tilde\pi)$ satisfying
\begin{equation}
  \label{eq:pr_identity}
  \tilde{\mathcal{L}}(\theta)\,\tilde\pi(\theta) = \mathcal{L}(\theta)\,\pi(\theta)
\end{equation}
leaves the posterior, and the evidence $Z$, unchanged \citep{chen2018improvingefficiencyrobustnessnested,chen2019bayesianposteriorrepartitioning}. Posterior repartitioning typically exploits this freedom by fitting a tractable distribution $\tilde\pi(\theta)$ to the posterior recovered from a fast, low-fidelity pilot run, and then running nested sampling at production settings with the repartitioned prior $\tilde\pi(\theta)$ and corresponding likelihood
\begin{equation}
  \label{eq:pr_likelihood}
  \tilde{\mathcal{L}}(\theta) = \mathcal{L}(\theta)\,\frac{\pi(\theta)}{\tilde\pi(\theta)}.
\end{equation}
Provided $\tilde\pi$ has support everywhere the posterior does, this is an exact identity, theoretically preserving the posterior and evidence. On the other hand, whether a run finds the posterior is a separate, empirical question, and furthermore the sampling process may introduce bias if the repartitioned prior is misspecified. Since $\tilde\pi$ is fit to approximate the posterior itself, the effective compression from prior to posterior, $D_\mathrm{KL}$, in the repartitioned run is small. By Eq.~\eqref{eq:runtime}, a pilot that fits the posterior well therefore yields a substantial reduction in the number of nested sampling iterations required, at the one-off cost of the pilot run and the mixture fit.

\subsection{Posterior fitting with Student-\texorpdfstring{$t$}{t} mixtures}
\label{sec:studentt_fitting}
We take the repartitioned prior $\tilde\pi(\theta)$ to be a mixture of $K$ multivariate Student-$t$ distributions \citep{peel2000robust} with component-specific degrees of freedom $\nu_k$, location vectors $\mu_k$, scale matrices $\Sigma_k$, and weights $w_k$:
\begin{equation}
  \label{eq:studentt_mixture}
  \tilde\pi(\theta) = \sum_{k=1}^{K} w_k\, t_{\nu_k}(\theta \mid \mu_k, \Sigma_k),
  \qquad \sum_{k=1}^{K} w_k = 1, \quad w_k \geq 0,
\end{equation}
where $t_{\nu_k}(\theta \mid \mu_k, \Sigma_k)$ is the density of Eq.~\eqref{eq:student_t_pdf}.

We fit the parameters $\phi = \{w_k, \mu_k, \Sigma_k, \nu_k\}$ to $n$ equally-weighted posterior samples $\{\theta_i\}_{i=1}^{n}$ drawn from the pilot run by minimising the negative log-likelihood
\begin{equation}
  \label{eq:nll}
  \mathrm{NLL}(\phi) = -\frac{1}{n}\sum_{i=1}^{n} \log \sum_{k=1}^{K} w_k\, t_{\nu_k}(\theta_i \mid \mu_k, \Sigma_k),
\end{equation}
which is a Monte Carlo estimate of the forward KL divergence $D_\mathrm{KL}(\mathcal{P} \,\|\, \tilde\pi)$ up to the additive constant $H[\mathcal{P}]$ (Appendix~\ref{app:nll_forward_kl}).

We exploit JAX's automatic differentiation (AD) \citep{jax2018github,frostig} to obtain the Hessians of $\log\mathcal{P}$ cheaply at the mode locations, which seed the mixture components (Eq.~\eqref{eq:sigma_seed}), in the same spirit as recent differentiable-model inference pipelines such as LITMUS \citep{mcdougall2025litmusbayesianlagrecovery} and ALCS \citep{lovick2026alcs}. The fit is done in two stages, summarised in Algorithm~\ref{alg:studentt_flowchart}. The locations $\mu_k$ are set to the modes of $\log\mathcal{P}(\theta)$ found by gradient ascent from the posterior sample locations, and each scale matrix is seeded from the Hessian $H_k = \nabla^2 \log\mathcal{P}(\mu_k)$ via the Student-$t$ relation between a mode's Hessian and its scale matrix (Eq.~\eqref{eq:student_t_hessian_mode}),
\begin{equation}
  \label{eq:sigma_seed}
  \Sigma_k = -\frac{\nu + d}{\nu}\, H_k^{-1}.
\end{equation}
Duplicate modes are merged by squared Mahalanobis distance under the pilot samples' global covariance $\hat\Sigma_0$: any pair with $(\mu_j - \mu_k)^\top \hat\Sigma_0^{-1} (\mu_j - \mu_k) < \tau$ is collapsed to its higher-$\log\mathcal{P}$ member. The weights $w_k$, tail weight $\nu$, and per-component scale factors are then fit by minimising Eq.~\eqref{eq:nll} with the $\mu_k$ held fixed.

\begin{algorithm}[ht!]
  \caption{Student-$t$ mixture fitting (Section~\ref{sec:studentt_fitting})}
  \label{alg:studentt_flowchart}
  \begin{algorithmic}[1]
    \Statex \textbf{Input:} posterior samples $\{\theta_i\}$, log-posterior $\log\mathcal{P}(\theta)$
    \Statex \textbf{Stage 1: find modes}
    \State Run gradient ascent on $\log\mathcal{P}$ from the posterior sample locations $\theta_i$
    \State Keep the distinct optima as locations $\mu_k$
    \State At each $\mu_k$, compute $H_k=\nabla^2\log\mathcal{P}(\mu_k)$ by AD and set $\Sigma_k=-\tfrac{\nu+d}{\nu}H_k^{-1}$, with $\nu$ at an initial value
    \State Merge modes closer than $\tau$ in Mahalanobis distance, keeping the higher $\log\mathcal{P}$
    \Statex \textbf{Stage 2: fit weights and tails}
    \State With $\mu_k$ fixed, minimise the NLL over $w_k$, $\nu_k$.
    \State Inflate $\Sigma_k\to f\,\Sigma_k$
    \State Marginalise to the parameters of interest $\theta_s$
    \Statex \textbf{Output:} $\tilde\pi(\theta_s)=\sum_k w_k\,t_{\nu_k}(\theta_s\mid\mu_k,\Sigma_k)$
  \end{algorithmic}
\end{algorithm}

The specific implementation and tuning of this procedure were set using test runs on the WFI\,J2033$-$4723 dataset. They may be optimised further for other datasets, which we do not pursue here. For the runs here, we set the scale-inflation factor $f=2$ (each component scale matrix is doubled, $\Sigma_k \to 2\Sigma_k$, widening its linear extent by $\sqrt{2}\approx1.4$) and the merge threshold $\tau=1.5$. The Hessian-informed route of Algorithm~\ref{alg:studentt_flowchart} is principled, as it seeds each component from the curvature at its mode. Earlier priors in this work were fitted by a simpler route instead, seeding every component from the sample covariance and refitting the locations, tail weights and scale matrices by gradient descent. This also gave valid repartitioned priors on which the sampler converged to the posterior successfully, as shown in the results of Section~\ref{sec:grid77}. In one paired comparison on a WFI pilot, the Hessian-informed prior gave a nested sampling run about a third faster, with a tighter mixture more heavily dominated by a single component at the main mode. However, a tighter prior is not always preferable, for example in transfer between runs; the location and width of the mixture matter most. We empirically found that without the Hessian-informed approach the mixture fitting worked just as well for robust posterior recovery, provided that sufficient support over the central mode was ensured. The Hessian-informed fit also overfits less: on samples from held-out converged runs it describes the posterior better than the unseeded fit, even though the unseeded fit reaches a lower training loss. The Hessian-informed mixture therefore captures the posterior geometry better, consistent with its tighter prior and the speedup above. However, the overfit mixture still works as a repartitioned prior in the runs where it was used: it covers the central mode, and the repartitioning identity keeps the result exact in principle, so what is lost is some of the speedup. Further fine-tuning of a Hessian-based approach that also guarantees support could be achieved in future work, using some sort of adaptive inflation factor. However, for our purposes the mixture fitting carried out was sufficient.

\subsection{Cross-model inference}
We introduce a novel technique of using posterior repartitioning across different forward models, with the intent to make the process of sampling the
time delay robust to mode evaporation. Conventionally, posterior repartitioning uses an inexpensive pilot run to train a normalising flow, or another learned approximation to the posterior \citep{prathaban2025acceleratednestedsamplingposterior,prathaban2026leveraging}. \citet{prathaban2025acceleratednestedsamplingposterior} note that the low-resolution pilot can ``miss small secondary modes and features of the true posterior'', which causes problems when it is used as the repartitioned prior. This risk is acute here, as the failure rates depend on the sampler settings, and the mode that can be missed is the central, true peak rather than a small secondary one (Section~\ref{sec:uninformed_cost}). Here, we instead fit the marginal distribution of parameters that we expect to remain similar in the posterior when the model changes. For our inference, the time delays are observed to be very stable across runs (the posterior means of the WFI forward models differ by at most $1.3$ of the repartitioned prior's standard deviations, Section~\ref{sec:mislocation}), consistent with the delays agreeing within the error across kernel and mean-function choices \citep{Kroupa_2026}, which makes them ideal candidates to train a cross-run prior, and we include the magnitude offsets alongside them.

A low $n_\text{live}$ pilot run can therefore fail to converge to the true posterior peak, and so may not yield a useful posterior approximation. We must instead use schemes of cross-model information sharing from converged posteriors, or downsampling to more tractable likelihood targets, in order to build useful repartitioned priors.

In general, say we have a parameter space $\Theta = (\theta_s, \theta_n)$, where $\theta_s$ are the shared parameters between runs we wish to transfer and $\theta_n$ are nuisance parameters. The scheme requires that the original prior separates as a product over the two,
\begin{equation}
  \label{eq:prior_separable}
  \pi(\theta_s, \theta_n) = \pi(\theta_s)\,\pi(\theta_n).
\end{equation}
Taking $\tilde{\pi}(\theta_s, \theta_n) = \tilde{\pi}(\theta_s)\,\pi(\theta_n)$, where $\tilde{\pi}(\theta_s)$ is a repartitioned prior obtained from a previous run, Eq.~\eqref{eq:pr_likelihood} then gives a valid posterior repartitioning scheme in the sense of Eq.~\eqref{eq:pr_identity}, transferring the shared-parameter target while leaving the nuisance-parameter prior untouched. For the quasar time delay framework, we may use this scheme to transfer the time-delay posterior from a converged run to a new run, which in our runs gave convergence of the time-delay parameter despite the W-shaped pathology.

To obtain the marginal prior $\tilde{\pi}(\theta_s)$, we fit a Student-$t$ mixture
on the full parameter space posterior samples $\{\theta_s, \theta_n\}$ and
marginalise to the shared parameters $\theta_s$ using the formulae in Appendix~\ref{app:student_t}. This gives a Student-$t$
mixture repartitioned prior $\tilde{\pi}(\theta_s)$ which we may use for the
cross-model repartitioning.

\section{Cross-kernel repartitioning}
\label{sec:cross_kernel}

Before generalising across kernels, we isolate the effect on a single forward model: repeated-seed ensembles of the exponential-kernel run (zero flexknots, $n_\text{live}=270$, $n_\text{delete}=27$), with and without a Student-$t$-mixture prior repartitioned on the full parameter set. The standard ensemble fails to lock onto the delay peak in $39\%$ of runs; the repartitioned ensemble in none. Restricting to converged runs, the evidence scatter tightens by $14.5\times$ and the median wall time falls by $2.7\times$, consistent with the reduced $D_\mathrm{KL}$.

To measure the robustness of this process, we start with a Student-$t$ mixture repartitioned prior trained on a successful run of the exponential kernel with zero flexknots. This provides a marginalised prior for the two time delays $\Delta t_{\text{AB}} , \ \Delta t_{\text{AC}}$. We then run each remaining kernel with zero flexknots for repeated seeds, first without repartitioning and then using this repartitioned prior on the time delays. For kernels up to the single-component spectral mixture SM$_1$, the repartitioned runs brought the reported error bars $\sigma$ closer to the empirical scatter $\sigma_\text{emp}$, with a lower $D_\mathrm{KL}$ and so a shorter expected runtime. Most importantly, every repartitioned run converged to the reference delay.

\subsection{Cross-model results}
\begin{table}
  \centering
  \caption{WFI\,J2033$-$4723 time delays (days): marginalised over the $77$ forward models (this work), the reference delays of \citet{Kroupa_2026}, and the combined PyCS values of \citet{Bonvin_2019}. $\Delta t_{\text{BC}}$ for this work and \citet{Kroupa_2026} follows from the other two.}
  \label{tab:wfi_delays}
  \setlength{\tabcolsep}{4pt}
  \begin{tabular}{lccc}
    \toprule
    Delay & This work & Kroupa 2026 & Bonvin 2019 \\
    \midrule
    $\Delta t_{\text{AB}}$ & $34.8\pm1.9$ & $34.7\pm1.9$ & $36.2^{+0.7}_{-0.8}$ \\
    $\Delta t_{\text{AC}}$ & $-23.8\pm2.5$ & $-24.0\pm2.5$ & $-23.3^{+1.2}_{-1.4}$ \\
    $\Delta t_{\text{BC}}$ & $-58.6\pm3.1$ & $-58.7\pm3.1$ & $-59.4\pm1.3$ \\
    \bottomrule
  \end{tabular}
\end{table}

The forward model marginalised delays match the reference delays of \citet{Kroupa_2026}, whose light curves we use so that the results are directly comparable. Notably, these values agree within $1\sigma$ with the PyCS delays of \citet{Bonvin_2019} (Table~\ref{tab:wfi_delays}). This is not a like-for-like comparison, as the COSMOGRAIL collaboration (COSmological MOnitoring of GRAvItational Lenses) uses a longer baseline than the inherited dataset, but our method agrees with the more precise PyCS result. Further runs would be required with the longer COSMOGRAIL light curves in order to compare the uncertainties provided by each method.

\begin{figure}
  \centering
  \includegraphics[width=\columnwidth]{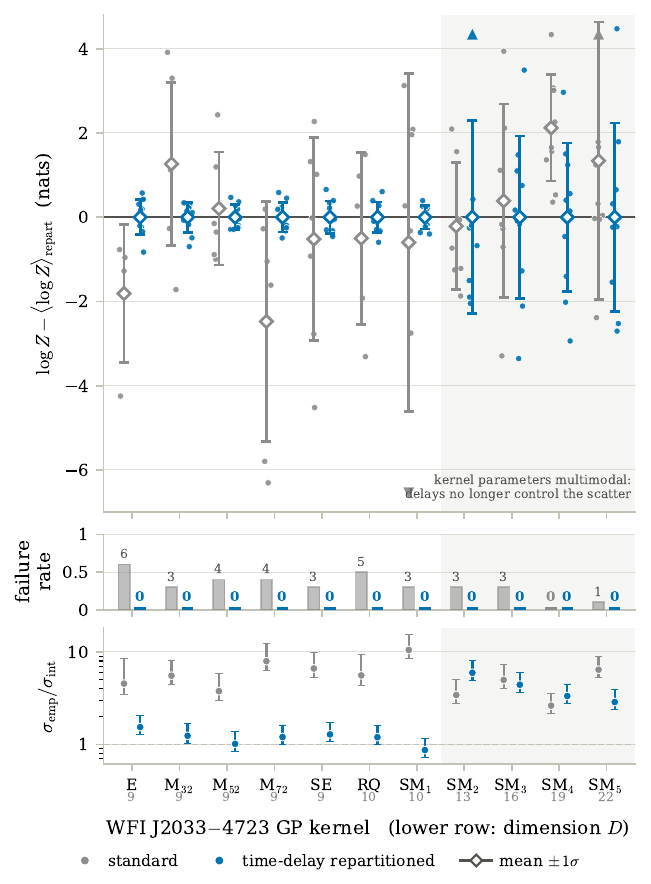}
  \caption{Per-kernel comparison for WFI\,J2033$-$4723 (zero flexknots, $n_\text{live}=270$, $n_\text{delete}=27$), standard against the time-delay repartitioned sampling runs. \emph{Top}: converged-seed $\log Z$ relative to that kernel's repartitioned-run mean. \emph{Middle}: fraction of seeds unconverged. \emph{Bottom}: faithfulness ratio $\sigma_\text{emp}/\sigma_\text{int}$ of the converged runs; unity (dashed) is faithfully reported uncertainty. In the shaded region the spectral-mixture kernel parameters are themselves multimodal and contribute variance, which repartitioning the delays does not address.}
  \label{fig:marg_armA_forest}
\end{figure}

Fig.~\ref{fig:marg_armA_forest} repeats this comparison across all eleven WFI\,J2033$-$4723 \citep{vuissoz2008cosmograil} kernels with zero flexknots, ten seeds per kernel, for both the standard and the repartitioned runs. For every kernel up to and including the single-component spectral mixture SM$_1$, the marginal time-delay-only repartitioned prior converges all ten seeds. For this fixed fitted proposal, it collapses the converged evidence scatter to $\sigma_\text{emp}\approx0.3$--$0.4$ nats and brings the faithfulness ratio $\sigma_\text{emp}/\sigma_\text{int}$ to between $0.9$ and $1.6$. In contrast, the standard ensembles lose $30$--$60\%$ of their seeds to convergence away from the reference delay and scatter several times more widely. Beyond SM$_1$ the spectral-mixture posterior exhibits multimodality in the kernel parameters, which becomes the leading order effect on sampler runtime variance. In our runs, repartitioning the time delays gave convergence to the true time-delay mode, but did not address the multimodality of the spectral-mixture kernel parameters. We therefore see no change in the evidence scatter or faithfulness ratio beyond SM$_1$.

\subsection{Robustness to prior mislocation}
\label{sec:mislocation}

\begin{figure}
  \centering
  \includegraphics[width=\columnwidth]{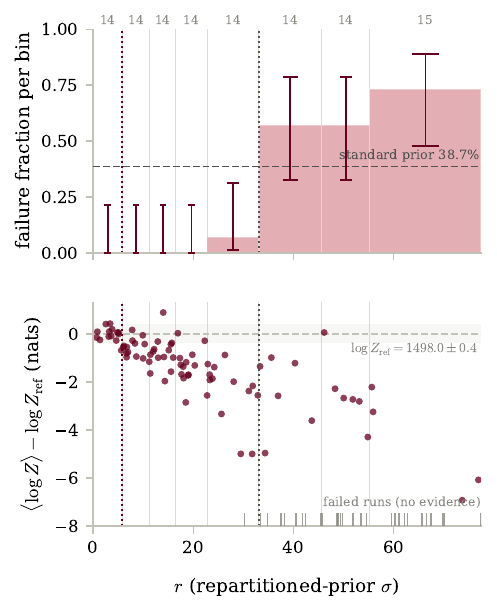}
  \caption{Offset $r$ is the distance of the shifted repartitioned prior's centre from the reference delay, in prior standard deviations (WFI\,J2033$-$4723). Top: fraction of runs that failed to recover the delay, in equal-count bins (run counts above; 95\% Wilson intervals); the dashed line is the $38.7\%$ standard-prior failure rate. Bottom: $\log Z$ bias of each converged run; ticks mark failed runs. Dotted lines: $r\approx6$, where the bias exceeds the reference uncertainty, and $r\approx33$, beyond which failures exceed the standard-prior rate.}
  \label{fig:offset_sweep_recovery}
\end{figure}

To investigate the robustness of repartitioning the time delays across forward models, we consider the case in which the true posterior peak shifts between models. Taking the fitted Student-$t$ mixture repartitioned prior for the exponential kernel with zero flexknots, we shift the delay coordinates of every component by a common offset in a uniformly distributed direction $\varphi$ and run with the shifted prior. We measure the offset $r$ as the distance of the shifted prior's centre from the reference delay of \citet{Kroupa_2026}, in standard deviations of the repartitioned prior itself ($2.5$ and $2.9$ days in $\Delta t_\mathrm{AB}$ and $\Delta t_\mathrm{AC}$). Across WFI, the posterior mean delays of the forward models differ by up to $1.3$ of these standard deviations. Up to $r\approx30$ we observed no failures to converge to the time-delay peak ($0/65$ runs; Fig.~\ref{fig:offset_sweep_recovery}), suggesting the posteriors obtained using repartitioning between runs are robust to an offset in the repartitioned prior. However we observe a negative bias to the evidence for offsets beyond $r \approx 6$, indicating the evidence is less robust to this offset. To counteract this effect we may inflate the covariance further to ensure that the repartitioned prior is not overly tight and that any shift between runs remains in the $r \lesssim 6$ offset regime. Alternatively, the repartitioned prior could be re-fitted on the new posterior and the run repeated, which should reduce this bias. This may be costly for more expensive runs, but for cheaper runs it offers a way of correcting the evidence and providing more reliable error bars.

\subsection{Production results}
\label{sec:grid77}
\begin{figure*}
  \centering
  \includegraphics[width=\textwidth]{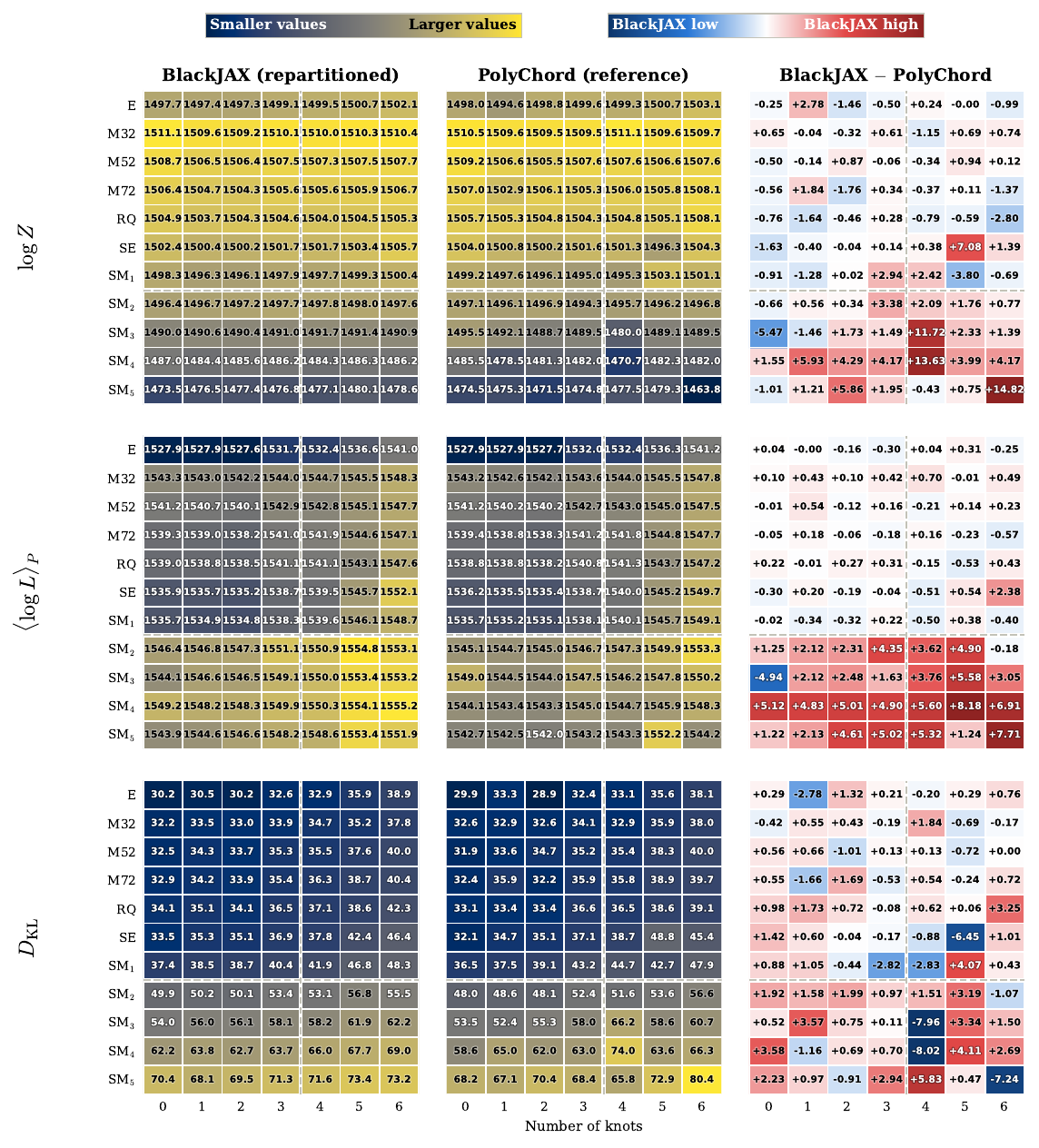}
  \caption{Evidence comparison across all 77 forward models for WFI\,J2033$-$4723. Rows show $\log Z$, $\langle\log\mathcal{L}\rangle_{\mathcal{P}}$ and $D_\mathrm{KL}$; columns show cross-run repartitioned \textsc{BlackJAX} results (left), the \textsc{PolyChord} reference values of \citet{Kroupa_2026} (centre), and their difference, \textsc{BlackJAX} $-$ \textsc{PolyChord} (right; red where \textsc{BlackJAX} is higher). Left and centre panels share a colour scale in each row. Dashed lines mark where sorted-uniform priors enter: below SM$_1$ the spectral-mixture frequencies of SM$_{Q\geq2}$ are sorted, and from four knots the interior flexknot positions are sorted.}
  \label{fig:grid77_combined}
\end{figure*}

To demonstrate the effectiveness of the technique, we used the method to reproduce the 77 model variants previously analysed with \textsc{PolyChord} \citep{Handley2015} by \citet{Kroupa_2026}.
We employed a scheme of cross-model repartitioning in order to run nested sampling on each of the 77 model variants while observing no failures to converge to the reference delay in any of them. Fig.~\ref{fig:grid77_combined} shows the results, which largely match the values reported with \textsc{PolyChord}. Differences between the legacy runs and the newer repartitioned runs may be due to mode evaporation effects influencing $\langle\log\mathcal{L}\rangle_{\mathcal{P}}$, or stochastic variation in $D_\mathrm{KL}$. Agreement is good up to SM$_1$, apart from a few forward models (largest for the squared-exponential kernel with five knots, $+7.1$ nats). In the SM$_{Q\geq2}$ models \textsc{BlackJAX} is higher in 23 of the 28 forward models, by up to $14.8$ nats, plausibly because their highly multimodal kernel parameters are difficult to sample. In these models $\langle\log\mathcal{L}\rangle_{\mathcal{P}}$ is also higher in 26 of the 28 forward models, suggesting the repartitioned runs find higher-likelihood modes of the multimodal parameters, although in the three largest differences $D_\mathrm{KL}$ contributes as much or more. We propose this is due to better sampler efficiency in exploring the unrepartitioned parameters. Repartitioning should ensure that, in whitened space, the live points are evenly distributed across their dimensions. This gives slices a greater range of proposal directions that point towards other modes of the unrepartitioned parameters, allowing them to be better sampled.

The evidence $Z$ is invariant under repartitioning (Eq.~\eqref{eq:pr_identity}), but its decomposition (Eq.~\eqref{eq:evidence_decomposition}) is not. A repartitioned run natively reports $\langle\log\tilde{\mathcal{L}}\rangle_{\mathcal{P}}$ and $D_\mathrm{KL}(\mathcal{P}\,\|\,\tilde\pi)$, both defined against the repartitioned pair $(\tilde{\mathcal{L}}, \tilde\pi)$, whereas the \textsc{PolyChord} reference grid reports them against the original $(\mathcal{L}, \pi)$. To place the two on the same footing we recover the original-prior decomposition from the repartitioned run's own posterior. Since repartitioning leaves the posterior $\mathcal{P}$ unchanged, we recompute $\langle\log\mathcal{L}\rangle_{\mathcal{P}}$ (Eq.~\eqref{eq:evidence_decomposition}) using the same stored nested-sampling weights $\omega_i$, but with the original log-likelihood recovered at each sample from the repartitioned one as
\begin{equation}
  \label{eq:orig_logl}
  \log\mathcal{L}(\theta_i) = \log\tilde{\mathcal{L}}(\theta_i) - \log[\pi(\theta_i)/\tilde\pi(\theta_i)],
\end{equation}
using the stored prior densities. The original-prior compression then follows from the invariant evidence,
\begin{equation}
  \label{eq:orig_dkl}
  D_\mathrm{KL}(\mathcal{P}\,\|\,\pi) = \langle\log\mathcal{L}\rangle_{\mathcal{P}} - \log Z.
\end{equation}
This is the orig-$\log\mathcal{L}$ correction applied to every forward model in Fig.~\ref{fig:grid77_combined}.

\section{Downsampling and repartitioning for uninformed time-delay inference}
\label{sec:model}

Published HE0435$-$1223 time-delay analyses use curve shifting with PyCS \citep{Bonvin_2017,Millon2020PyCS3}. Its third time delay and longer observing baseline make direct nested sampling with a broad delay prior substantially more demanding than for WFI\,J2033$-$4723 under the scaling assumptions of Section~\ref{sec:more_datapoints}. Posterior repartitioning allows us to concentrate sampling around a candidate delay while retaining the original broad-prior inference, rather than adopting a narrow scientific prior as in \citet{Kroupa_2026}.
However, this requires information on the location of the time-delay mode,
which we wish to obtain in a fully Bayesian framework without relying on existing
literature values, as for future datasets this information will not be available.
To get around the computational cost, we downsample the number of epochs used in the GP likelihood evaluation, to begin to constrain the time-delay parameters. We then use the posterior obtained to repartition the full-resolution likelihood, to robustly recover the time-delay parameters. Retaining a fraction $q$ of the epochs reduces the cost of a likelihood evaluation by $q^{3}$ while widening the central time-delay peak, so the mode is both cheaper and easier to find.

\subsection{Subsampling the GP}
Let $\mathcal{L}^{*}$ denote the likelihood evaluated on a random subset of the epochs $\{\mathbf{y}_j\}$, each retained independently with probability $q$, so that
\begin{equation}
  \label{eq:downsampled_likelihood}
  \mathcal{L}^{*}(\theta) = p(\{\mathbf{y}_j\} \mid \theta).
\end{equation} Because a Gaussian process restricted to a subset of epochs is itself a Gaussian process, $\mathcal{L}^{*}$ is the \emph{exact} likelihood of the retained data rather than an approximation to $\mathcal{L}$, and $\mathcal{P}^{*}$ below is a genuine posterior. We sample the corresponding downsampled posterior
\begin{equation}
  \label{eq:downsampled_posterior}
  \mathcal{P}^{*}(\theta) \propto \mathcal{L}^{*}(\theta)\,\pi(\theta),
\end{equation}
and fit a Student-$t$ mixture $\tilde\pi$ to its samples as in Section~\ref{sec:studentt_fitting}, marginalised to the shared parameters $\theta_s$ via Appendix~\ref{app:student_t}.

The repartitioning identity of Eq.~\eqref{eq:pr_identity} places no requirement on how $\tilde\pi$ is obtained, only that it retain support everywhere the posterior $\mathcal{P}$ does. The fit uses only posterior samples, not the evidence, so the pilot sampler could be any method that finds the mode; we use nested sampling because it handles the multimodal delay posterior. We may therefore carry $\tilde\pi$ across resolutions: the same scheme of Eq.~\eqref{eq:pr_likelihood} applies unchanged, repartitioning the \emph{full} likelihood with $\tilde\pi(\theta_s, \theta_n) = \tilde\pi(\theta_s)\,\pi(\theta_n)$ carried from the downsampled fit. Thus $\int \tilde{\mathcal{L}}\tilde\pi \, \mathrm{d}\theta = Z$ is the full-resolution evidence, recovered at the cost of a run whose compression is set by $\mathcal{P}^{*}$ rather than by $\pi$.

\subsection{Application to HE0435\texorpdfstring{$-$}{-}1223}
\label{sec:he_pipeline}

As a worked example of the downsampling scheme of Section~\ref{sec:model} applied to a real 4-image system, we run the full pairwise to joint pipeline for HE0435$-$1223 (COSMOGRAIL/H0LiCOW dataset, $884$ epochs, \citealt{Bonvin_2017}), a strategy also used for this system by \citet{hojjati2013robust}. The scheme proceeds in the five stages summarised in Algorithm~\ref{alg:he_pipeline_flowchart}. We initially construct pairwise image comparison likelihoods, and sample
each one to constrain the time delay. We fit a Student-$t$ mixture to each of these obtained delays.

Then, we repartition the downsampled multi-delay likelihood with
\begin{equation}
  \label{eq:pairwise_pooled_prior}
  \tilde{\pi}_1(\theta_s) = \prod_{i=1}^{3} t_{\nu_i}\!\left(\Delta t_{\text{A}i} \mid \mu_i, \Sigma_i\right),
\end{equation}
the product of the three per-pair Student-$t$ fits, in order to jointly constrain the time delays, which in principle guarantees robust mode finding. This allows us to fit a multivariate Student-$t$ distribution to build a repartitioned prior for the full-resolution likelihood, which would be too expensive to sample without repartitioning or a constrained prior. Each of these priors is mixed with a $10\%$ uniform component over the full prior range, $\tilde\pi \to 0.9\,\tilde\pi + 0.1\,\pi_\mathrm{U}$, so that it keeps support wherever $\pi$ does. The WFI\,J2033$-$4723 priors of Section~\ref{sec:cross_kernel} have no such floor and rely on the heavy Student-$t$ tails.

\begin{algorithm}[ht!]
  \caption{Pairwise-to-joint repartitioning pipeline for HE0435$-$1223 (Section~\ref{sec:he_pipeline})}
  \label{alg:he_pipeline_flowchart}
  \begin{algorithmic}[1]
    \State Perform downsampled pairwise NS runs comparing image A with B, C and D.
    \State Fit a Student-$t$ mixture to each pair's samples, with all seeds combined, take its exact marginal on that pair's delay, and compose the three marginals independently into $\tilde\pi_1(\theta_s)$ (Eq.~\eqref{eq:pairwise_pooled_prior}).
    \State Repartition a downsampled \emph{joint} NS run of all four light curves with $\tilde\pi_1$.
    \State Fit a successor Student-$t$ mixture $\tilde\pi_2(\theta_s)$ to the joint downsampled run's samples.
    \State Repartition the full-resolution NS run with $\tilde\pi_2$.
  \end{algorithmic}
\end{algorithm}

\begin{table}
  \centering
  \caption{HE0435$-$1223 time-delay posterior (mean $\pm\,1\sigma$, days) from the full-resolution repartitioned run (exponential kernel, zero knots), against an unrepartitioned pilot run on the narrow, literature-centred prior of \citet{Kroupa_2026} (Table~\ref{tab:forward_model_priors}, row~2) and \citet{Bonvin_2017}.}
  \label{tab:he_final_delays}
  \setlength{\tabcolsep}{4pt}
  \begin{tabular}{lccc}
    \toprule
    Delay & This work & Narrow pilot & Bonvin 2017 \\
    \midrule
    $\Delta t_{\text{AB}}$ & $-8.65\pm0.46$ & $-8.65\pm0.47$ & $-8.8\pm0.8$ \\
    $\Delta t_{\text{AC}}$ & $-1.27\pm0.38$ & $-1.28\pm0.38$ & $-1.1\pm0.7$ \\
    $\Delta t_{\text{AD}}$ & $-14.78\pm0.43$ & $-14.79\pm0.44$ & $-13.8\pm0.9$ \\
    \bottomrule
  \end{tabular}
\end{table}

The recovered delays are given in Table~\ref{tab:he_final_delays}, alongside the independently constructed narrow-prior pilot and the values of \citet{Bonvin_2017}.

\begin{figure*}
  \centering
  \includegraphics[width=\textwidth]{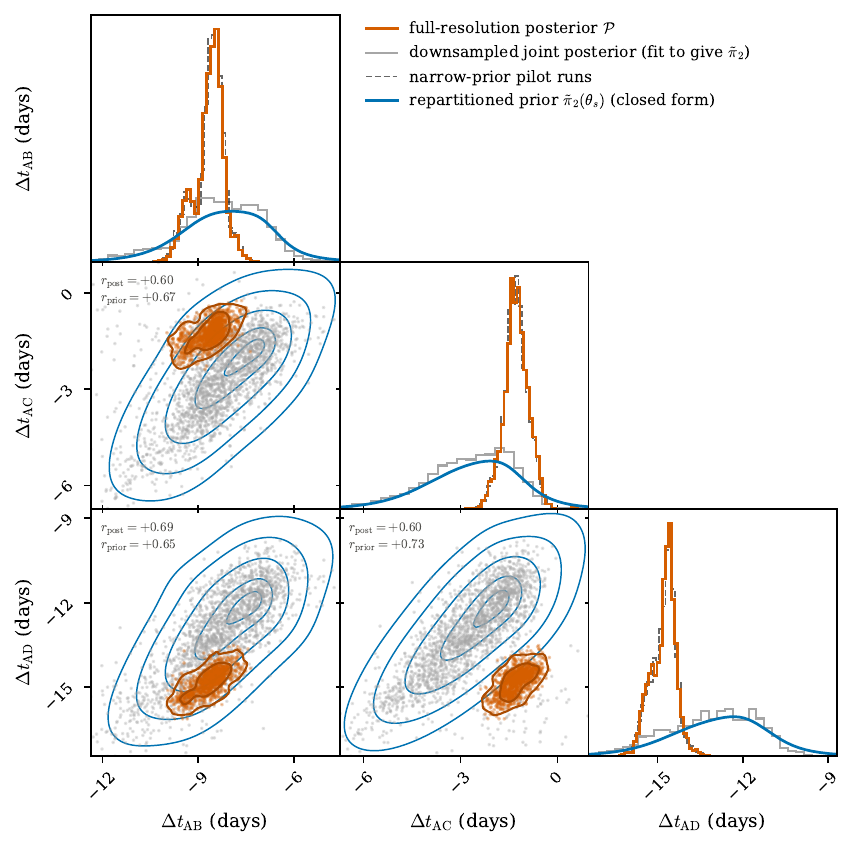}
  \caption{Successor repartitioned prior $\tilde\pi_2(\theta_s)$ (smooth Student-$t$ mixture, closed-form; blue line and 2D density contours) for HE0435$-$1223 on the three time-delay dimensions $(\Delta t_{\text{AB}}, \Delta t_{\text{AC}}, \Delta t_{\text{AD}})$, shown against two posteriors: the downsampled-likelihood joint posterior it is fit to (Section~\ref{sec:he_pipeline} stage 3; grey) and the full-resolution exponential kernel posterior it repartitions (orange). Both posteriors are nested-sampling weighted-sample sets, drawn here as 1D step histograms of unit area on the diagonal and as sample scatters in the lower-corner panels, with $68$ and $95\%$ contours for the full-resolution posterior; $r_{\text{post}}$ and $r_{\text{prior}}$ annotate the pairwise correlations of the full-resolution posterior and of the closed-form prior. An independent narrow-prior pilot run (faint black dashed histograms) is overplotted and agrees with the full-resolution posterior in all three delays.}
  \label{fig:he0435_delay_corner}
\end{figure*}

Fig.~\ref{fig:he0435_delay_corner} shows the successor repartitioned prior $\tilde\pi_2(\theta_s)$ (smooth, from its closed-form Student-$t$ mixture expression) against the full-resolution posterior it repartitions (histogram, drawn from the run's nested-sampling posterior samples), for the three time-delay dimensions. The posterior lies within the prior's support, away from its centre. Its means agree with the independent narrow-prior pilot to within $0.01$\,days in all three delays (Table~\ref{tab:he_final_delays}).

\section{Application to RXJ1131\texorpdfstring{$-$}{-}1231}
\label{sec:rx_pipeline}

RXJ1131$-$1231 presents the same obstacle as HE0435$-$1223: it is a four-image system with three independent delays and $707$ epochs, compared with $884$ for HE0435$-$1223. Treating the cadences and remaining sampler factors as comparable, Eq.~\eqref{eq:compute_cost} gives the nominal cost ratio $T_\mathrm{RXJ}/T_\mathrm{HE}\sim(707/884)^{6+3\alpha}\simeq0.19$--$0.26$ for $0\leq\alpha\leq1/2$. This gives only a factor of four to five reduction relative to HE0435$-$1223, leaving direct uninformed inference prohibitively expensive under the same assumptions. Repartitioning makes the analysis tractable by reducing the sampling burden, but full-resolution likelihood evaluations retain the cubic Cholesky cost, so even repartitioned runs remain computationally expensive. Two delays are of order one day, while the third is of order $100$ days, so choosing a narrow prior around each requires prior knowledge of their locations. We downsample the likelihood so that a wide target distribution can be tractably obtained and used to repartition, and we do so with no information from literature time-delay values. The resulting pipeline uses a downsampled likelihood and subsequent cross-run repartitioning to constrain the time delays and marginalise across forward models, in an analysis similar to that of \citet{Kroupa_2026}.

\subsection{Pairwise delay search}
\label{sec:rx_spanning_tree}

We therefore reuse the pairwise-to-joint pipeline of Section~\ref{sec:he_pipeline} (Algorithm~\ref{alg:he_pipeline_flowchart}) from Stage 3 onwards, with one added stage. First, a downsampled joint run is repartitioned with $\tilde\pi_1$. We then fit a successor mixture $\tilde\pi_2(\theta_s)$ to its samples and marginalise it to the three delays and three magnitude offsets. A full-resolution pilot run (exponential kernel, zero knots) is repartitioned with $\tilde\pi_2$, and we fit a Hessian-informed mixture (Algorithm~\ref{alg:studentt_flowchart}) to the pilot, marginalised to the same six parameters, to give $\tilde\pi_3$. Finally, $\tilde\pi_3$ repartitions every (kernel, $n_\text{fk}$) forward model of the grid, and we record the evidence via the repartitioning identity (Eq.~\eqref{eq:pr_identity}) and the delay posterior for each model. The other difference is upstream, in how $\tilde\pi_1$ itself is built. Unlike HE0435$-$1223, the three pairwise comparisons directly involving the reference image A do not all constrain a delay here. The pairwise runs for $\Delta t_{\text{AB}}$ and $\Delta t_{\text{AC}}$ did not reliably converge to a central delay at our production settings, which suggests that these pairings alone constrain their delays poorly. In contrast, the other four pairwise delays ($\Delta t_{\text{AD}}$, $\Delta t_{\text{BC}}$, $\Delta t_{\text{BD}}$, $\Delta t_{\text{CD}}$) are each recovered to within a few days. We therefore run all six pairwise comparisons of the four light curves and combine them in self-consistent sets: any three pairs that link all four images fix the three delays without contradiction, e.g.\ $\Delta t_{\text{AC}} = \Delta t_{\text{AD}} - \Delta t_{\text{CD}}$. We draw Monte Carlo samples of the three delays; each sample is a joint draw of all three, taken from one of the $16$ such sets chosen uniformly at random. We keep every sample, so samples from the poorly converged pairs are also included, with the delays further constrained by the later stages. We fit these samples with a Student-$t$ mixture prior $\tilde\pi_1(\theta_s)$ on the three delays only, with the $10\%$ uniform floor of Section~\ref{sec:he_pipeline}. The six-parameter priors (delays and magnitude offsets) enter only at the later stages.

\subsection{Kernel and mean-function selection}
\label{sec:rx_selection}

The model-averaged delays (Fig.~\ref{fig:rx_delay_corner}) are $\Delta t_{\text{AB}}=-0.55\pm0.45$, $\Delta t_{\text{AC}}=+1.07\pm0.49$ and $\Delta t_{\text{AD}}=-91.33\pm0.54$\,days, where positive $\Delta t_{\text{A}i}$ means image $i$ leads A. These are internal uncertainties from one run per forward model, evidence-weighted over the grid. For the same light curves, \citet{Tewes_2013} report $+0.7\pm1.2$, $+1.1\pm1.5$ and $-90.6\pm1.4$\,days, so our $\Delta t_{\text{AD}}$ differs by $0.5\sigma$. Our $\Delta t_{\text{AB}}$ has the opposite sign to theirs, but both lie within about $1\sigma$ of zero and the two agree within their uncertainties. Our uncertainties are smaller than the PyCS errors, which are derived from simulated light curves; we expect a joint GP posterior to tighten with the number of epochs, but have not tested this.

\begin{figure}
  \centering
  \includegraphics[width=\columnwidth]{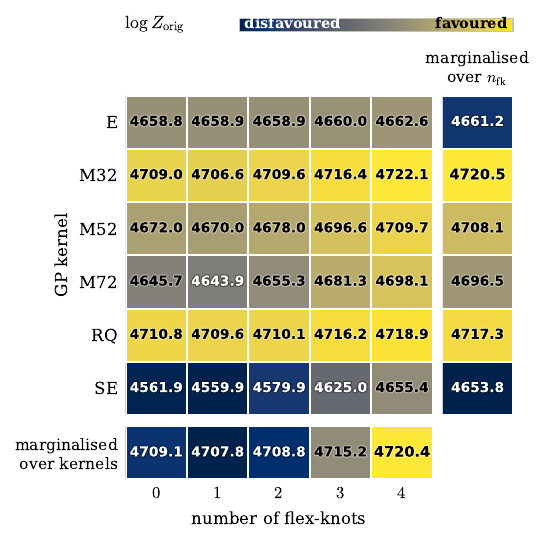}
  \caption{Recovered log-evidence $\log Z_\text{orig}$ for
    RXJ1131$-$1231 over the GP kernel $\times$ flexknot count model grid. Every
    forward model is a single full-resolution nested-sampling run; all but the pilot (exponential kernel, $n_\text{fk}=0$) are repartitioned with the
    \emph{same} prior $\tilde\pi_3(\theta_s)$ over the three delays and
    three magnitude offsets (Section~\ref{sec:rx_spanning_tree}), itself built from one
    full-resolution Exp-kernel pilot with no literature delay input, over all six
    kernels at $n_\text{fk}=0$--$4$. A spectral-mixture model (SM$_1$,
    $n_\text{fk}=0$) was also run but is not shown, so as not to imply a
    ranking that would need the same flexknot sweep run for it too. Colour
    and printed value are the evidence recovered under the original,
    pre-repartitioning likelihood via Eq.~\eqref{eq:pr_identity}. The
    right-hand column shows how well each kernel explains the data without
    committing to a flexknot count: its evidence marginalised over
    \mbox{$n_\text{fk}=0$--$4$}. The bottom row likewise shows each flexknot count
    marginalised over kernels. Marginalising averages the evidence $Z$, not
    $\log Z$, with equal prior weights on the models, so the result is
    dominated by the best models; these cells are coloured on their
    own scale.}
  \label{fig:rx_evidence_grid}
\end{figure}

\begin{figure*}
  \centering
  \includegraphics[width=\textwidth]{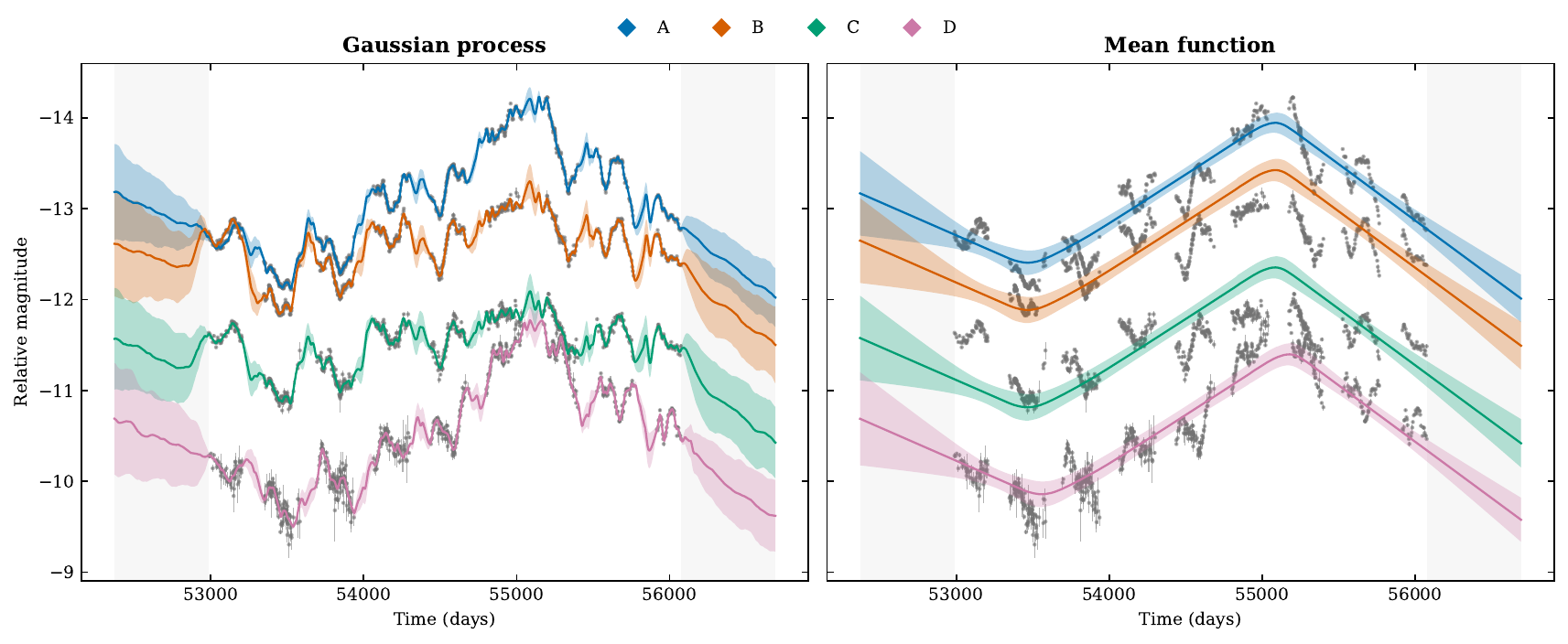}
  \caption{Model-averaged predictive for RXJ1131$-$1231 over the forward models of the grid, weighted by evidence. Bands show the weighted mean $\pm1\sigma$; grey points are the data. \emph{Left}: the full GP predictive
    for the four light curves. \emph{Right}: the
    flexknot mean function alone, showing the deterministic non-stationary
    drift (Section~\ref{sec:rx_selection}). Style after Fig.~2 of
    \citet{Kroupa_2026}.}
  \label{fig:rx_gp_predictive}
\end{figure*}

\begin{figure}
  \centering
  \includegraphics[width=\columnwidth]{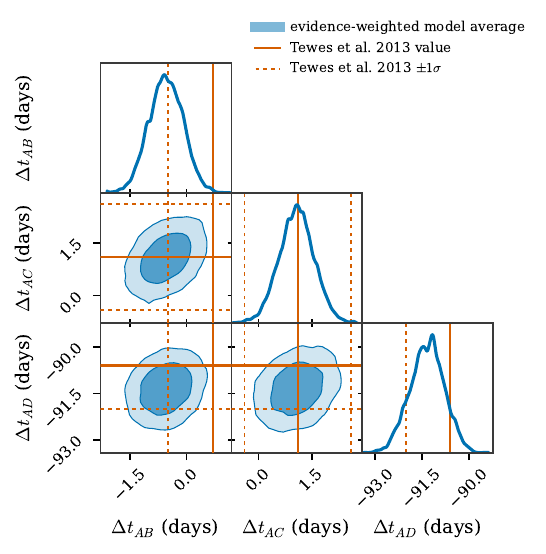}
  \caption{Evidence-weighted model-averaged delay posterior for
    RXJ1131$-$1231 ($68$ and $95\%$ highest-posterior-density contours).
    Vertical and horizontal lines mark the \citet{Tewes_2013} delay
    (solid) and its $\pm1\sigma$ interval (dashed), drawn independently
    for each delay as their curve shifting analysis provides no joint
    covariance. Axes are zoomed to the model-averaged posterior; the
    Tewes lines run off some panels.}
  \label{fig:rx_delay_corner}
\end{figure}

The outputs of the runs are shown in Figs.~\ref{fig:rx_evidence_grid} and~\ref{fig:rx_gp_predictive}. A preference for non-stationarity is observed. We ran flexknot counts up to $n_\text{fk}=4$ as the scope of this analysis; for every kernel the evidence at $n_\text{fk}=4$ exceeds that at $n_\text{fk}=3$, by $2.6$ to $30$ nats, so the evidence may not be at its maximum within the chosen models. We again observe a preference for the Mat\'ern-3/2 (M32) and rational quadratic (RQ) kernels over the damped random walk (DRW), showing that the variability in RXJ1131$-$1231 has more memory than a DRW exhibits. The DRW is the Mat\'ern-$1/2$ kernel and is Markovian, i.e. memoryless; M32 is the next in the Mat\'ern sequence, and the lowest-order Mat\'ern kernel with memory \citep{Rasmussen2005}. M32 is likewise preferred for WFI\,J2033$-$4723, both by \citet{Kroupa_2026} and in our repartitioned grid (Fig.~\ref{fig:grid77_combined}), and for HE0435$-$1223, though not B\,1608$+$656 \citep{Kroupa_2026}. Our result therefore further supports \citet{Yu_2025}, who suggest that AGN behaviour is often non-Markovian and exhibits memory.

\section{Discussion}
\label{sec:discussion}

The two repartitioning schemes apply to different cases, and we use them together to run a large grid of forward models tractably on the harder system RXJ1131$-$1231 (Section~\ref{sec:rx_spanning_tree}). Downsampling (Section~\ref{sec:model}) is used for determining an unknown delay, or a parameter in general, from a fully uninformed prior, as the pilot needs neither prior knowledge nor a converged run. Cross-run repartitioning (Section~\ref{sec:cross_kernel}) is used in the case where a converged run already exists and other, similar forward models must be fitted, for example other kernels on the same data, which requires a choice of which parameters can be transferred. Uninformed analysis of new photometry, as required for LSST, begins with the first case, and the second then extends a converged result across forward models.

\subsection{Application to LSST data}
Future data produced by LSST requires uninformed, blind analysis of time delays, as the magnitude of data produced will be too large to allow human tuning of the analysis pipeline, providing a challenge to methods which are sensitive to favourable initialisation settings. Here, we aim to make uninformed Bayesian inference on unseen photometry feasible in runtime. Future refinement could then measure new time delays with error bars that are interpretable within a Bayesian framework, which is an advantage over optimiser-based approaches. These error bars remain conditional on the forward model: marginalising over kernel and mean-function models reduces the systematic from the assumed quasar variability, but not that from changes in the delays themselves due to microlensing \citep{Tie_Kochanek_2018,Chen_2018_mltd}. A natural benchmark for mock LSST-like data is the Time Delay Challenge \citep{Dobler_2015,Liao2015}, whose synthetic light curves span a range of cadences, season lengths and delays, including shorter and gappier data than the long light curves analysed here; we leave testing our methods on it to future work.

\subsection{Parallels with continuous gravitational-wave searches}
The problem posed by the W-shaped pathology of the time-delay likelihood is one of a needle in a haystack. As \citet{Skilling2006reply} wrote in his reply to the discussants, ``No sampling method is EVER going to find the primary flagpole in the middle of the waves of a secondary ocean. That's not a comment on nested sampling --- it is a comment on sampling methods in general.''
Hence parallels can be found to the work we do here in other fields that require samplers to find a thin likelihood peak in a poorly conditioned likelihood surface. One such field is the search for continuous gravitational waves from rapidly rotating neutron stars \citep{jaranowski1998data,tenorio2021search}.
Here, a semi-coherent search for the signal is employed \citep{ashton2018hierarchical}. The data are split serially in time into non-overlapping segments, so that MCMC chains can converge to the posterior. The number of segments is then reduced, and the MCMC chain converges further. This is parallel to the downsampling and repartitioning approach we employ here for uninformed time-delay inference in the intractably hard quadruply lensed quasars. However, it differs in what is carried between stages: the walkers from each stage continue into the next, along a ladder of segment numbers chosen to be optimal, so the likelihood changes as the run proceeds. Repartitioning instead restarts each run from a prior with support over the whole posterior, so it is exact in principle, and it also returns the evidence through the repartitioning identity (Eq.~\eqref{eq:pr_identity}). It could be iterated through the data segments in the same way as the ladder. In practice a poorly located or overly tight repartitioned prior does bias the evidence of a finite run (Fig.~\ref{fig:offset_sweep_recovery}), but widening the fitted prior is a principled mitigation of this bias, at the cost of speed (Section~\ref{sec:widening}).

Skilling's limit applies to any search from the prior: finding a domain of prior fraction $v$ may take of order $1/v$ exploratory samples \citep{Skilling2023idea}. Downsampling does not remove this limit but changes where it bites. Retaining a fraction $q$ of the epochs broadens the central peak and reduces the cost of a likelihood evaluation by $q^{3}$, so a pilot run can find it with tractable settings. Repartitioning then carries the located peak to the full-resolution run, whose remaining compression $D_\mathrm{KL}(\mathcal{P}\,\|\,\tilde\pi)$ is small. A search for a $1/v$ domain is thereby replaced by a sequence of feasible ones. This relies on continuity: the downsampled posterior must be discoverable at a tractable size and must overlap the support of the full posterior. If the peak appears only beyond the tractable size, or moves discontinuously as epochs are added, the method cannot find it.

\subsection{Parallels with materials-science nested sampling}
The failure we document has a long precedent in nested sampling for materials science, where it is called extinction \citep{Partay2021materials}. In that literature the modes are basins of an energy landscape, and the likelihood threshold is an energy limit. A mode that occupies much less than $1/n_\text{live}$ of the prior volume is unlikely ever to be sampled \citep{Partay2010configurational}, and the risk of missing a disconnected region entirely decreases with its size \citep{Partay2014hardspheres}. A mode that is not already populated cannot be reached once the rising threshold cuts it off \citep{Martiniani2014superposition}, and a populated mode can lose all of its live points by chance \citep{Partay2021materials,Buchner2026}. Low-amplitude modes are likewise lost in astronomical applications \citep{FerozHobson2008multimodal}. The remedies there are larger live populations \citep{Higson2019dynamic}, swapping in known low-energy modes found by global optimisation while keeping the sampling unbiased \citep{Martiniani2014superposition}, and estimating the uncertainty from independent runs \citep{Partay2021materials}. Posterior repartitioning has the same aim as the second of these, using a preliminary step to locate the modes, but achieves it by changing the prior, which leaves the posterior and evidence unchanged.

\subsection{CARMA versus Cholesky}
Nested sampling cost separates into the cost of one likelihood evaluation and the cost of exploring the posterior (Eq.~\eqref{eq:runtime}), and posterior repartitioning addresses the second. Thus the other natural area to explore for further speedup would be to avoid the Cholesky bottleneck, which some other areas of inference have managed to bypass \citep{ForemanMackey2017,Ambikasaran2016}. Where the scale of the data often makes $\mathcal{O}(N^3)$ prohibitively expensive, state-space and other structured-covariance methods give exact likelihoods that scale linearly with the number of epochs \citep{Delisle2020,Kelly_2014}. Examples are the continuous-time autoregressive moving average (CARMA) models of \citet{Kelly_2014}. They require a kernel with a finite-dimensional state-space form, such as the exponential or half-integer Mat\'ern kernels. TD-CARMA \citep{Meyer_2023}, building on \citet{Tak_2017}, applies this to doubly lensed quasars with nested sampling: the two images are merged into one CARMA process by shifting the second by the delay, so the likelihood is evaluated at a cost linear in the number of epochs, and microlensing is a polynomial regression rather than a kernel, which preserves the state-space form. The microlensing term of our forward model is a squared-exponential kernel, which has no exact finite-dimensional form and can only be approximated \citep{Solin2015}; per-image terms and separate observation calendars are not themselves the obstacle \citep{Delisle2022}.

Our preliminary investigations did not find a faster implementation for the full model, for one practical and one fundamental reason. First, in practice, the matrices in our problem are of order $10^3$, which is small compared with the sizes that fast solvers target but expensive when evaluated many times in batches during nested sampling. For CPU-based inference, state-space methods would give an immediate advantage, as serial computation immediately gives a speedup. On a GPU, however, dense Cholesky is highly parallel and many matrices of this size fit on one device. A serial state-space solver would need a very large batch to use the GPU well, and parallel scans \citep{Sarkka2021,Corenflos2022} carry overheads, in line with the move towards GPU computation for nested sampling and the use of \textsc{BlackJAX} for accelerated sampling. 

Second, and fundamentally, an exact state-space treatment is not possible for the full model, as the squared-exponential microlensing term can only be approximated. Whether a sufficiently accurate approximation keeps a speedup is unclear, as it may need many high-order terms, increasing the state dimension and eroding the advantage. A Mat\'ern microlensing kernel would avoid the approximation but defines a different forward model, whose effect on the delays, evidences and runtime would need to be checked. This may be viable future work, but here we concentrate on robustly performing inference with the given forward model. Fundamentally, with the tools available to us, any modelling of time-delay inference has to choose between two options. One is to restrict to kernels with a finite-dimensional state-space form, as TD-CARMA does with a polynomial microlensing model; the flexknot mean functions and half-integer Mat\'ern kernels used here are compatible with this, so in principle only the microlensing term would need to change. The other is to keep general kernels and instead employ approaches such as posterior repartitioning to make the inference tractable without changing evaluation cost. These act on different factors of Eq.~\eqref{eq:runtime}, the evaluation cost $T_\mathcal{L}$ and the exploration cost, so they are not exclusive: a state-space likelihood could be combined with posterior repartitioning in GPU nested sampling, which is potentially a natural next step, and a cheaper state-space model could also supply the pilot posterior that repartitions the more general model used here.

\subsection{An alternate tractable target}
The current process of randomly downsampling the light curve discards a large amount of information for a single run in order to make the likelihood tractable. This is a limitation for a pipeline, as the random choice of retained epochs introduces stochasticity into mode discovery, even though the likelihood of the retained data is exact. We would prefer to use methods which use the full data and are tractable for samplers to explore. An alternative way to construct a cheaper likelihood is to make the covariance matrix block diagonal. Reducing the dense covariance matrix to $N_\text{blocks}$ diagonal blocks reduces the Cholesky decomposition cost quadratically with the number of blocks, and hence gives a more tractable likelihood. While this is less extreme than the cubic cost of pruning the data as currently done, only offering a quadratic speedup in evaluation time, this is potentially a more justifiable approach than downsampling. Whether this approximation retains more information about the time delay, and how it affects discovery of the central peak, remains to be tested with repartitioning.

Note that any such scheme of weakly constraining the time delay and then repartitioning a full-resolution run is valid. This is because posterior repartitioning is exact for any repartitioned prior that has support over the true posterior. Exchanging the method of generating the repartitioned prior should therefore not affect the final posterior, and should not introduce negative bias provided the prior is sufficiently broad over the true posterior (Fig.~\ref{fig:offset_sweep_recovery} shows the evidence is biased when the prior is mislocated). With fewer informative epochs, the central time-delay peak can broaden, making it easier for the pilot run to find. The scaling argument in Section~\ref{sec:more_datapoints} describes how the width of the region from which a sampler can discover that mode affects sampling cost; it does not require the posterior width itself to scale as $1/n_\text{ep}$.

\subsection{Sufficiently widening the target mixture}
\label{sec:widening}
A limitation of posterior repartitioning is that, with an overly tight repartitioned prior, the sampler becomes biased towards that prior and cannot explore the parameter space. In our process of fitting the mixture, we double the scale matrix of each fitted mixture component ($\Sigma_k \to 2\Sigma_k$, i.e.\ linear widths $\times\sqrt{2}\approx1.4$) to broaden the fitted prior. However, this requires finer tuning to balance the risk of being overly tight against the loss of efficiency gain. For our purposes, a much wider prior is preferred. We primarily aim to achieve tractability through repartitioning, so fitting the posterior well is secondary to running with sampler settings orders of magnitude faster than the theoretically required settings for guaranteed convergence. However, the factor of two used here is an arbitrary choice. Widening the fitted prior is a principled mitigation of the bias from a mislocated prior, but the more it is widened, the more of the speedup is lost: the sampling run must compress through more nats, since the cost scales with $D_\mathrm{KL}$ (Eq.~\eqref{eq:runtime}). In the limit of large widening the mixture approaches a flat prior over the delay range and the benefit of repartitioning is removed. Intermediate widths may balance robustness against bias, which we have not tested, as it would require either tuning or a flexible approach.
More general approaches of variable widening such as those used in $\beta$-flows \citep{prathaban2025acceleratednestedsamplingposterior} could be employed to make the method more robust in future by allowing the mixture width to vary between an unrepartitioned full-width prior and a tight posterior fit. This remains as future work. Theoretically this allows samplers to explore the wings of the posterior if the repartitioned prior has minimal support at large time delays, while maintaining the speedup benefits of repartitioning. The exactness of repartitioning should also hold, since a widened prior retains support over the true posterior.

\section{Conclusion}
\label{sec:conclusions}
For future feasibility of Bayesian TDI, we require that pipelines are fast, autonomous and robust. Faster algorithms for determining the time-delay posterior across models are required, as current methods are limited in runtime. Future monitoring requires real-time processing to keep up with throughput. This is currently a limiting factor for the pipeline, even with the techniques discussed above, because of the cost of the Cholesky evaluation. Further advances in GPU native sampling and GPU hardware accelerating the likelihood evaluation will provide the necessary speedups to allow for faster processing of pipelines such as ours. However, these speedups will not match the increase of many orders of magnitude in sampler resolution required to guarantee convergence on the harder tier of runs such as HE0435$-$1223 and RXJ1131$-$1231. We have demonstrated that repartitioning is a robust and efficient method that, in our runs, made the full-resolution samplers converge reliably on the time-delay posterior peak across multiple runs, either via a scheme of cross-model information transfer, or via downsampling and repartitioning with the widened posterior peak. The repeated-seed tests are on WFI\,J2033$-$4723; HE0435$-$1223 and RXJ1131$-$1231 are single worked examples of the pipeline, agreeing with an independent narrow-prior run and with the literature respectively. These steps could be chained into an automated pipeline. Inexpensive downsampled runs detect an unknown time delay, and the full-resolution runs are then repartitioned from the obtained delay, which in principle ensures convergence.

In the future we hope advances in GPU hardware and sampler efficiency will continue to further bring the cost down of inference on the given forward models to bring this technique closer to becoming a viable standard approach given the theoretical appeal of a Bayesian approach to the problem. We envision that similar more refined versions of the methods presented here may allow for end to end robust automated pipelines that can be applied to new LSST photometry for fully uninformed inference, and allow for posteriors to be tractably updated as new data is released. 

\section*{Acknowledgements}
We thank Toby Lovick for frequent discussions on the mechanics of nested sampling; Metha Prathaban for discussions on posterior repartitioning, sampler mixing and parallels with gravitational-wave inference; and Kaisey Mandel for discussions on time-delay inference and the Time Delay Challenge. This work used the DiRAC Extreme Scaling service (Tursa) at the University of Edinburgh, managed by the EPCC, and the DiRAC Data Intensive service (CSD3) at the University of Cambridge, managed by the University of Cambridge University Information Services, both on behalf of the STFC DiRAC HPC Facility (www.dirac.ac.uk). The DiRAC service at Edinburgh and the DiRAC component of CSD3 at Cambridge were funded by BEIS, UKRI and STFC capital funding and STFC operations grants. DiRAC is part of the UKRI Digital Research Infrastructure. We acknowledge the use of \textsc{BlackJAX} \citep{cabezas2024blackjax}, \textsc{anesthetic} \citep{Handley2019} and JAX \citep{frostig}. AI tools assisted with coding and editing.

\section*{Conflicts of Interest}

The authors declare no conflicts of interest.

\bibliographystyle{rasti}
\bibliography{references}

\appendix

\section{Prior distributions}
\label{app:priors}

Table~\ref{tab:forward_model_priors} reproduces the parameter ranges of \citet[Table~I]{Kroupa_2026}. Here $\Delta t_\mathrm{range}=t_{n_\text{ep}}-t_1$ is the observing baseline, $\bar y_\mathrm{A}$ is the mean magnitude of the reference image, and $f_\mathrm{Nyquist}=n_\text{ep}/(2\Delta t_\mathrm{range})$.

Our uninformed runs use row~(1), including the HE0435$-$1223 and RXJ1131$-$1231 pipelines; row~(2) records the literature-centred prior used for HE0435$-$1223 by \citet{Kroupa_2026}. In that row, $\mathrm{mean}$ and $\mathrm{std}$ refer to the delay estimates of \citet{hojjati2013robust}. The displayed flexknot choices give the full inherited grid; the RXJ1131$-$1231 grid uses $n_\mathrm{fk}=0,\dots,4$. For multi-component spectral mixtures, the implementation also orders the frequencies within the displayed bounds to remove component relabelling. These are the original model priors $\pi$, preserved by the likelihood correction when sampling with a repartitioned prior $\tilde\pi$. In the downsampled HE0435$-$1223 and RXJ1131$-$1231 runs, the retained epochs are drawn at random, fixed for each run by its seed, and shared by all curves and pairs that use that seed and retention probability.

\begin{table}
  \centering
  \caption{Prior ranges for the forward model, reproduced from \citet[Table~I]{Kroupa_2026}. All ranges carry uniform priors, with a discrete uniform prior on the listed knot counts; ``Sorted'' denotes an ordered uniform prior. Row~(1) is the broad delay prior used for uninformed inference in this work. Row~(2) is retained to document the literature-centred HE0435$-$1223 prior in the source paper.}
  \label{tab:forward_model_priors}
  \renewcommand{\arraystretch}{1.5}
  \begin{tabular}{@{}ll@{}}
    \toprule
    Parameter & Prior range \\
    \midrule
    (1) $\Delta t_{\mathrm{AB}}$, $\Delta t_{\mathrm{AC}}$, $\Delta t_{\mathrm{AD}}$
      & $[-\Delta t_\mathrm{range},\Delta t_\mathrm{range}]$ \\
    (2) $\Delta t_{\mathrm{AB}}$, $\Delta t_{\mathrm{AC}}$, $\Delta t_{\mathrm{AD}}$
      & $[\mathrm{mean}-10\cdot\mathrm{std},\mathrm{mean}+10\cdot\mathrm{std}]$ \\
    \midrule
    $\Delta m_{\mathrm{A}j}$ for $j\in\{\mathrm{B},\mathrm{C},\mathrm{D}\}$
      & $[\min_i(\mathbf{y}_j-\bar y_\mathrm{A})_i,\max_i(\mathbf{y}_j-\bar y_\mathrm{A})_i]$ \\
    $n_\mathrm{fk}$ & $\{0,1,\dots,6\}$ \\
    $c_\mathrm{fk}$
      & $[\min_i(\mathbf{y}_\mathrm{A}-\bar y_\mathrm{A})_i,\max_i(\mathbf{y}_\mathrm{A}-\bar y_\mathrm{A})_i]$ \\
    $y_1^{(\mathrm{fk})},\dots,y_{n_\mathrm{fk}}^{(\mathrm{fk})}$
      & $[\min_i(\mathbf{y}_\mathrm{A}-\bar y_\mathrm{A})_i,\max_i(\mathbf{y}_\mathrm{A}-\bar y_\mathrm{A})_i]$ \\
    $t_2^{(\mathrm{fk})},\dots,t_{n_\mathrm{fk}-1}^{(\mathrm{fk})}$
      & $\mathrm{Sorted}([t_1,t_{n_\text{ep}}])$ \\
    \midrule
    $A$, $w_q$, $A_\mu$
      & $\left[0,\max_i\sqrt{\frac{\max_j(\mathbf{y}_i)_j-\min_j(\mathbf{y}_i)_j}{2}}\right]$ \\
    $\ell$, $\ell_q$, $\ell_\mu$ & $[0,\Delta t_\mathrm{range}]$ \\
    $\alpha$ & $[0,10]$ \\
    $f_q$ & $[0,f_\mathrm{Nyquist}]$ \\
    $\sigma$ & $[0,\max_{i,j}(\boldsymbol{\sigma}_i)_j]$ \\
    \bottomrule
  \end{tabular}
\end{table}

\section{Gaussian process kernel families}
\label{app:kernels}

The stationary kernels $k(\tau)$, $\tau = |t-t'|$, marginalised over in Section~\ref{sec:bayesian_modelling} are the following (see \citealt{Rasmussen2005} for the Mat\'ern and rational quadratic kernels). The Mat\'ern kernel of order $a$ (written $\nu$ by \citealt{Kroupa_2026}, renamed here to avoid collision with the Student-$t$ tail weight $\nu$ of Section~\ref{sec:studentt_fitting}) is
\begin{equation}
  \label{eq:matern_kernel}
  k_a(\tau) = A^2 \frac{2^{1-a}}{\Gamma(a)}
  \left(\frac{\sqrt{2a}}{\ell}\tau\right)^{\!a}
  \mathcal{K}_a\!\left(\frac{\sqrt{2a}}{\ell}\tau\right),
\end{equation}
with amplitude $A$, length scale $\ell$, and $\mathcal{K}_a$ the modified Bessel function of the second kind. Half-integer $a = j + \tfrac{1}{2}$ gives a $j$-times mean-square differentiable process: $a = \tfrac{1}{2}$ is the exponential (E) kernel, equivalent to the damped random walk of \citet{Kelly_2009}, $a \in \{\tfrac{3}{2}, \tfrac{5}{2}, \tfrac{7}{2}\}$ give the M32, M52 and M72 kernels, and $a \to \infty$ the squared exponential (SE).

The rational quadratic kernel
\begin{equation}
  \label{eq:rq_kernel}
  k_\text{RQ}(\tau) = A^2 \left(1 + \frac{\tau^2}{2\alpha\ell^2}\right)^{-\alpha}
\end{equation}
adds a tail heaviness parameter $\alpha > 0$ to $(A, \ell)$, recovering the squared exponential as $\alpha \to \infty$. The spectral mixture kernel \citep{Wilson2013} of order $Q$,
\begin{equation}
  \label{eq:sm_kernel}
  k_Q(\tau) = \sum_{q=1}^{Q} w_q \exp\!\left(-\frac{2\pi^2\tau^2}{\ell_q^2}\right)\cos\!\left(2\pi f_q \tau\right),
\end{equation}
carries $3Q$ hyperparameters $\{w_q, \ell_q, f_q\}$, and grows in dimensionality quickly enough that it dominates sampler cost at large $Q$. We denote the order-$Q$ spectral mixture kernel SM$_Q$.

\section{Assumptions of the cost scaling}
\label{app:cost_scaling}

The scaling of Section~\ref{sec:more_datapoints} rests on the following assumptions.

\begin{enumerate}
  \item \textit{Discovery by initial prior draws.} Each live point, when initially drawn, essentially acts as an iid prior draw, and so discovers the central mode with probability equal to its prior volume. $K$ independent prior draws miss this region with probability $(1-v)^K\simeq e^{-Kv}$, so a fixed discovery probability requires $K\propto v^{-1}$. The initial population supplies $n_\text{live}$ such draws. This matches the materials-science result of \citet{Partay2010configurational,Partay2014hardspheres}, which is also noted in the spike-and-slab discussion of \citet{buchner2023nested} and by \citet{Buchner2026}. More generally, \citet{Skilling2023idea} observes that finding a domain occupying a fraction $v$ of the prior may require of order $1/v$ exploratory samples.
  \item \textit{Later discovery costs the same.} Subsequent constrained sampling can also discover the mode, but its effectiveness depends on mixing and the evolving likelihood threshold. If we assume each step independently has the same small probability of reaching the central mode, then additional inner MCMC steps of slice sampling would also give a linear increase in the number of chances of discovery at the same linear cost as adding live points, so we focus on the live point scaling required. In the time-delay likelihood, \citet[Sections~V.B--C]{Kroupa_structure_2026} explain how the rise towards the edge modes drives live points away from an initially missed central mode, and demonstrate improved convergence with more live points and poorer convergence for a wider observing window. We take $n_\text{live}\propto v^{-1}$ as an estimate based on live-point occupancy of the volume.
  \item \textit{The prior widens with the baseline.} For an uninformed analysis we take the delay-prior width to be $2\Delta t_\mathrm{range}$ as in \citet{Kroupa_2026}, with $\Delta t_\mathrm{range}\propto n_\text{ep}$ typically.
  \item \textit{The discovery region.} Let $w_k$ be the effective width along delay dimension $k$ of the region from which the sampler can discover the central mode, and approximate its prior-volume fraction by $v\sim\prod_{k=1}^{M}(w_k/2\Delta t_\mathrm{range})$ for $M$ delays, holding geometric and nuisance-parameter factors fixed. Even if these widths remain constant, $v\propto n_\text{ep}^{-M}$; if they contract with the posterior as $n_\text{ep}^{-1/2}$, as expected for regular, informative inference \citep{vandervaart1998}, the fraction falls as $n_\text{ep}^{-3M/2}$. Writing $w_k\propto n_\text{ep}^{-\alpha}$ with $0\leq\alpha\leq1/2$ spans these two regimes.
  \item \textit{Other runtime factors are comparable.} The remaining factors in Eq.~\eqref{eq:runtime} are held comparable between the two lenses, which with assumptions (i)--(iv) gives Eqs.~\eqref{eq:nlive_bound} and~\eqref{eq:compute_cost}.
  \item \textit{Normalisation.} To compare lenses we suppose that each effective discovery width spans $c$ sampling intervals, so $v\sim(c/n_\text{ep})^M$. For WFI\,J2033$-$4723 ($218$ epochs, two delays) and HE0435$-$1223 ($884$ epochs, three delays), with the same $c$,
  \begin{equation}
    \label{eq:R_he}
    \frac{n_{\text{live,HE}}}{n_{\text{live,WFI}}}
    \sim \frac{v_\text{WFI}}{v_\text{HE}}
    \sim \left(\frac{884}{218}\right)^2\frac{884}{c}
    \approx \frac{1.5\times10^4}{c}.
  \end{equation}
  We calibrate $c$ from the observed failure rate. Under assumption~(i) a run fails with probability $(1-v)^{n_\text{live}}\simeq e^{-n_\text{live}v}$; the standard WFI\,J2033$-$4723 ensemble at $n_\text{live}=270$ fails in $39\%$ of runs (Section~\ref{sec:cross_kernel}), giving $v\approx3.5\times10^{-3}$ and $c\approx13$. Eq.~\eqref{eq:R_he} then gives a ratio of $\sim10^3$, and with the $\approx158$ likelihood cost ratio $T_\text{HE}/T_\text{WFI}\sim2\times10^5$. The empirical $v$ also absorbs discovery by later moves (assumption~(ii)), and HE0435$-$1223 need not share the same $c$: a discovery region ten times larger in volume reduces the estimate tenfold, which still lies far outside the bounds of tractability.
\end{enumerate}

\section{Likelihood at coincident epochs}
\label{app:coincidences}

Let images A and B be observed at epochs $t_i$ and $t_j$, and let $\mathbf{z}=\mathbf{y}-\mathbf{m}$ be the residuals of both images at trial delay $\Delta t$. Epoch $t_j$ of B enters the kernel at $t_j+\Delta t$, so it \emph{coincides} with epoch $t_i$ of A when $\Delta t=t_i-t_j$. At a given $\Delta t$ each epoch of A can coincide only with $t_j=t_i-\Delta t$, so the coincident pairs are disjoint.

Assume $K_\mu=0$ (no microlensing term) and that both points of each coincident pair have noise variance $\sigma^2$. At a coincidence delay with $n$ coincident pairs, write $d_p=z^{\text{B}}_j-z^{\text{A}}_i$ and $\bar z_p=\tfrac12(z^{\text{A}}_i+z^{\text{B}}_j)$ for pair $p=(i,j)$. Then
\begin{equation}
  \label{eq:collision_identity}
  \log\mathcal{L}=\log\mathcal{L}_\text{merged}-\sum_{p=1}^{n}\left[\frac{d_p^2}{4\sigma^2}+\tfrac12\log(4\pi\sigma^2)\right],
\end{equation}
where $\mathcal{L}_\text{merged}$ is the likelihood of the data with each coincident pair replaced by the single point $\bar z_p$ with noise variance $\sigma^2/2$, and all other points unchanged. To see this, note that with $K_\mu=0$ the residuals are a Gaussian process $\mathbf{f}$ at the shifted times plus independent noise, and the two points of a pair share one latent value $f_p$. Completing the square in $f_p$ gives
\begin{equation*}
  \mathcal{N}(z^{\text{A}}_i;f_p,\sigma^2)\,\mathcal{N}(z^{\text{B}}_j;f_p,\sigma^2)=\mathcal{N}\!\big(\bar z_p;f_p,\tfrac{\sigma^2}{2}\big)\,\mathcal{N}(d_p;0,2\sigma^2).
\end{equation*}
The second factor does not involve the latent curve, so it leaves the integral over $\mathbf{f}$, which then sees only $\bar z_p$; the pairs are disjoint, so this applies to each in turn. The factorisation is exact because the latent curve cancels in $d_p$: the difference of a coincident pair is pure noise, independent of its mean and of all other data, so the pair is coupled to the rest of the likelihood only through $\bar z_p$, and $\mathcal{L}_\text{merged}$ retains every covariance. The identity holds for any mean function and kernel, but only at a coincidence delay. Because $\mathcal{L}_\text{merged}$ describes fewer points, it does not by itself compare a coincidence with nearby delays.

The comb and the split peak follow from an approximate argument. Move the trial delay a distance $\delta$ from the coincidence, so that each former pair is separated by $\delta$ in the kernel. Its difference $d_p$ then has variance
\begin{equation}
  v(\delta)=2\left[\sigma^2+k(0)-k(\delta)\right],
\end{equation}
which equals $2\sigma^2$ at the coincidence and grows with $|\delta|$ for the exponential kernel of the toy model. Between neighbouring coincidence delays, a cadence $h$ apart, $v$ rises from $2\sigma^2$ by at most $2[k(0)-k(h)]$, which is why the ratio $[k(0)-k(h)]/\sigma^2$ sets how deep a notch can be. Hold the residuals fixed. Neglect the correlations of the differences with each other and with the rest of the data, and the change of the rest of the likelihood with $\delta$. The pairs then contribute
\begin{equation}
  \Lambda(\delta)=-\frac{n}{2}\log v(\delta)-\frac{\sum_p d_p^2}{2\,v(\delta)}+\text{const},
\end{equation}
which, as a function of $v$, is largest at $v=\overline{d^2}\equiv n^{-1}\sum_p d_p^2$. If the pairs disagree by more than the noise, $\overline{d^2}>2\sigma^2$, then $\Lambda$ is smallest at the coincidence and rises on either side, so the coincidence is a notch. Repeated at every coincidence delay, this is the comb. For the exponential kernel $k(0)-k(\delta)$ grows linearly in $|\delta|$, so each notch is a cusp. Its slope is $k(0)/\ell$, so a notch is deep only when $[k(0)-k(h)]/\sigma^2\gg1$ for cadence $h$; for $\ell\gg h$, $k(0)-k(h)\approx k(0)\,h/\ell$, the variance barely changes between neighbouring coincidences, so the notches remain but are shallow and less sharp. The neglected terms can shift or remove a notch.

Because $\Lambda$ depends on $\delta$ only through $|\delta|$, its maxima, when $v(\delta)=\overline{d^2}$ has a solution, lie symmetrically at $\pm\delta_*$. If the true delay lies a distance $\delta_\text{true}$ from the coincidence, the expected value of $\overline{d^2}$ is $v(\delta_\text{true})$, so $\delta_*\approx\delta_\text{true}$ up to the scatter of $\overline{d^2}$: one maximum lies near the true delay and the other near its mirror image across the coincidence. The rest of the likelihood breaks this symmetry, so the noise realisation decides which maximum is higher, and the MAP can lie on the wrong side.

The same split occurs in the toy model of \citet{Kroupa_structure_2026}. With their $100$ epochs evenly spaced over $1000$\,d (cadence $10.10$\,d) and true delay $10$\,d, a grid evaluation of the likelihood on $9$--$11.2$\,d with only $\Delta t$ varied (a fixed-parameter calculation, not a sampler rerun) shows two peaks, near $10.0$ and $10.2$\,d, on either side of the deep notch at the coincidence delay $10.10$\,d, with the higher peak varying between noise realisations. A Laplace approximation at the mode nearest the truth would then lie several of its standard deviations from the mean of a posterior that covers both peaks; whether this explains the noise in their failure rates is untested.

\section{Relation between the precision matrix and the Hessian of a Student-\texorpdfstring{$\lowert$}{t} distribution}
\label{app:hessian_precision}
The Hessian of the log-density of a multivariate Student-$t$ distribution \citep{KotzNadarajah2004} with $\nu$ degrees
  of freedom, location vector $\mu$, and scale matrix $\Sigma$ is given by
\begin{equation}
  \label{eq:student_t_hessian}
  H(\mathbf{x}) = -\frac{\nu + d}{\nu + \delta(\mathbf{x})} \Sigma^{-1} + \frac{2(\nu + d)}{(\nu + \delta(\mathbf{x}))^2} \Sigma^{-1} (\mathbf{x} - \mu)(\mathbf{x} - \mu)^\top
\Sigma^{-1},
\end{equation}
where $\delta(\mathbf{x}) = (\mathbf{x} - \mu)^\top \Sigma^{-1} (\mathbf{x} - \mu)$ is the squared distance in the scale matrix $\Sigma$ (this is not the covariance of the distribution, which is $\tfrac{\nu}{\nu-2}\Sigma$ for $\nu > 2$).
At the mode $\mathbf{x} = \mu$, the Hessian simplifies to
\begin{equation}
  \label{eq:student_t_hessian_mode}
  H(\mu) = -\frac{\nu + d}{\nu} \Sigma^{-1},
\end{equation}
so the precision matrix $\Sigma^{-1}$ is proportional to the negative Hessian at the mode.
We use this property in two ways: to seed the scale matrix of each mixture component from the
Hessian obtained by automatic differentiation \citep{frostig} at the mode locations $\mu_k$, and to
adjust the tail weight $\nu$ while rescaling $\Sigma$ to keep the curvature at the mode fixed. The scale matrices,
tail weight and locations can then be fitted.

\section{Negative log-likelihood fitting as forward KL minimisation}
\label{app:nll_forward_kl}
The forward Kullback-Leibler divergence from the target $\mathcal{P}$ to a candidate mixture $\tilde\pi(\cdot\mid\phi)$ is
\begin{equation}
  \label{eq:forward_kl}
  D_\mathrm{KL}\!\left(\mathcal{P} \,\|\, \tilde\pi\right)
    = -\,\mathbb{E}_{\mathcal{P}}\!\left[\log\tilde\pi(\theta\mid\phi)\right] - H[\mathcal{P}],
\end{equation}
with $H[\mathcal{P}]$ the ($\phi$-independent) differential entropy of the target. Equally-weighted posterior samples $\{\theta_i\}_{i=1}^{n}$ estimate expectations under $\mathcal{P}$, so
\begin{equation}
  \label{eq:nll_mc}
  \mathrm{NLL}(\phi) = -\frac{1}{n}\sum_{i=1}^{n} \log\tilde\pi(\theta_i\mid\phi)
    \;\xrightarrow[n\to\infty]{}\;
    D_\mathrm{KL}\!\left(\mathcal{P}\,\|\,\tilde\pi\right) + H[\mathcal{P}],
\end{equation}
i.e.\ the NLL of Eq.~\eqref{eq:nll} is a Monte Carlo estimate of the forward-KL objective, so minimising it minimises the forward KL. For finite samples, the NLL is an empirical estimate of this objective and cannot ensure coverage of modes absent from the samples.

The forward direction is mass-covering: the integrand of Eq.~\eqref{eq:forward_kl} is weighted by $\mathcal{P}(\theta)$ and diverges wherever $\mathcal{P}(\theta)>0$ but $\tilde\pi(\theta\mid\phi)\to0$, so the fit is pushed to cover every mode of $\mathcal{P}$ represented in the samples, rather than, as the reverse divergence $D_\mathrm{KL}(\tilde\pi\,\|\,\mathcal{P})$ would allow, concentrate on the dominant one. This is what repartitioning needs: $\tilde{\mathcal{L}} = \mathcal{L}\,\pi/\tilde\pi$ (Eq.~\eqref{eq:pr_likelihood}) diverges wherever $\tilde\pi$ vanishes across posterior support, so a mass-covering fit helps keep the repartitioned run well behaved, with the Student-$t$ tails ($\nu$) giving further margin against a mislocated fit, the same property that motivates multivariate-$t$ proposals in importance sampling \citep{geweke1989bayesian}.

\section{Marginalised Student-\texorpdfstring{$\lowert$}{t} distribution}
\label{app:student_t}
Given a $d$-dimensional Student-$t$ distribution with $\nu$ degrees of freedom, location vector $\mu$, and scale matrix $\Sigma$, the probability density function is \citep{KotzNadarajah2004}
\begin{multline}
  \label{eq:student_t_pdf}
  f(\mathbf{x}) = \frac{\Gamma\left(\frac{\nu + d}{2}\right)}{\Gamma\left(\frac{\nu}{2}\right) \nu^{d/2} \pi^{d/2} |\Sigma|^{1/2}} \\
  \times \left[1 + \frac{1}{\nu} (\mathbf{x} - \mu)^\top \Sigma^{-1} (\mathbf{x} - \mu)\right]^{-(\nu + d)/2}.
\end{multline}

We may marginalise to a lower-dimensional subset of parameters $\Theta_s$ by integrating over the remaining parameters $\Theta_{-s}$, which gives
\begin{align}
  \label{eq:marginal_student_t}
  f(\Theta_s)
    &= \int f(\mathbf{x}) \,\mathrm{d}\Theta_{-s} \notag \\
    &= \frac{\Gamma\left(\frac{\nu + M}{2}\right)}{\Gamma\left(\frac{\nu}{2}\right) \nu^{M/2} \pi^{M/2} |\Sigma_{ss}|^{1/2}} \notag \\
    &\quad \times \left[1 + \frac{1}{\nu} (\Theta_s - \mu_s)^\top \Sigma_{ss}^{-1} (\Theta_s - \mu_s)\right]^{-(\nu + M)/2},
\end{align}
where $M$ is the number of parameters in $\Theta_s$, and $\Sigma_{ss}$ is the submatrix of $\Sigma$ corresponding to the parameters in $\Theta_s$.
Because marginalisation is closed under the multivariate Student-$t$ distribution, the tail weights of the marginalised Student-$t$ and the original Student-$t$ are exactly the same, and the marginalised distribution remains a Student-$t$ with the original $\nu$ degrees of freedom.

\end{document}